\documentclass[a4paper,12pt]{article}
\usepackage[T1]{fontenc}
\usepackage{graphicx,color}
\usepackage{amsmath,amsthm}
\usepackage{mathrsfs}
\usepackage{booktabs,caption}
\usepackage{natbib,newtxtext,setspace}
\definecolor{mycolor}{cmyk}{0.85,0.21,0,0.06}
\usepackage[colorlinks=true,linkcolor=mycolor,urlcolor=mycolor,citecolor=mycolor]{hyperref}
\usepackage[margin=2.3cm]{geometry}
\usepackage{microtype}

\setcitestyle{authoryear,round,aysep={,},yysep={,},citesep={;}}

\allowdisplaybreaks[1]
\theoremstyle{definition}
\newtheorem{proposition}{Proposition}
\numberwithin{equation}{section}

\newcommand{\doi}[1]{\url{https://doi.org/#1}}
\ExplSyntaxOn
\cs_set_eq:NN \paperbibstart \thebibliography
\cs_set_eq:NN \paperbibend \endthebibliography
\RenewDocumentEnvironment{thebibliography}{m +b}
  {
    \paperbibstart{#1}
    \tl_set:Nn \l_tmpa_tl {#2}
    \tl_replace_all:Nnn \l_tmpa_tl { -- } { ~to~ }
    \tl_use:N \l_tmpa_tl
  }
  {\paperbibend}
\ExplSyntaxOff

\begin{document}

\title{\bfseries Food Consumption Markets and Spatial Agglomeration}
\author{Lei Qin\thanks{471 Ebigase, Higashi-ku, Niigata, 950-8680, Japan.
Email: \href{mailto:qinlei6d@unii.ac.jp}{qinlei6d@unii.ac.jp}}\\
    Faculty of International Economic Studies, University of Niigata Prefecture}
\date{\today}
\pagestyle{plain}
\maketitle

\begin{abstract}
Food consumption is associated with minimum physical needs, quantity satiation, quality differentiation, and alternative modes of provision. 
This paper studies how those attributes affect urban concentration in a spatial general equilibrium. 
Households purchase across locations, while firms enter and compete for local labor and land. 
In the illustrative economy, a minimum requirement reduces restaurant enterprise measure by 65.8\%, yet spatial concentration changes little. 
Retail expands while restaurants contract. 
An upper quantity bound raises residential concentration and lowers employment concentration. 
Food-demand restrictions can hence change the composition of local services substantially while producing small and different residential and employment responses. 

\bigskip


\bigskip

\end{abstract}

\vfill
\newpage
\onehalfspacing

\section{Introduction}\label{sec:introduction}
Food consumption is essential to human activity and hence contributes to economic activity and spatial agglomeration.
Specifically, food consumption has the following attributes. 
(\romannumeral1) Necessity: there is a minimum quantity of food demanded.
(\romannumeral2) Satiation: there is a maximum quantity of food demanded.
(\romannumeral3) Quality differentiation: consumers can choose to raise food quality even before reaching the maximum quantity.
(\romannumeral4) Provision: consumers can choose between food retail and food service.
The last attribute directly influences spatial agglomeration: food retailers can operate in rural areas and affect many neighboring areas, while food service establishments provide ingredients and cooking services, hire low-income workers, and often operate in urban areas.

This paper investigates how these four attributes of food consumption affect spatial agglomeration in a spatial equilibrium model.
City population, workers' skills, and land at each location are fixed.
Households choose where to live and work and can buy food anywhere in the city.
The minimum requirement and satiation cap apply to each household's combined purchases of groceries and restaurant meals, measured in physical units.
Food firms choose price and quality, use local labor and land, and enter freely. 
To assess the effect of a small change in either bound at a regular equilibrium, first hold household locations fixed and allow markets and entry to adjust.
Equilibrium location shares change to first order exactly when these adjustments alter the relative appeal of pairs of residences and workplaces for at least one skill group.
Thus, retail can expand as restaurants contract even if households have no incentive to relocate. 

In a simulated city on an $11 \times 11$ grid, I introduce the two bounds separately and jointly, allowing for quality differentiation and both modes of provision throughout.
Imposing the minimum alone reduces the mass of restaurant firms by 65.8\%.
Retail expands enough that the two sectors' combined share of city employment falls by only 0.41 percentage points.
Residential and employment concentration also change little. 
With only the upper bound, residents become slightly more concentrated and jobs more dispersed.

The feedback between market size and firm location is central to new economic geography \citep*{krugman1991}. 
The spatial structure of this paper is closer to the quantitative spatial models (QSM) of cities in which commuting connects residential and workplace choices across many locations \citep*{ahlfeldt_etal2015,redding_rossihansberg2017}. 
Urban land use and shopping have been studied by \citet*{fujita_ogawa1982,anas_kim1996}, and residential sorting and endogenous amenities by \citet*{almagro_dominguez2025}.
Income effects and quality choice have been studied by \citet*{comin_lashkari_mestieri2021,handbury2021,bils_klenow2001}. 
Conditions for equilibrium in spatial models are studied by \citet*{allen_arkolakis_li2024}. 

Two studies of Japanese municipalities also distinguish food retail supply (FRS) from food service supply (FSS). 
\citet*{qin2026access} compares the spatial organization of the two sectors and shows that fewer and larger establishments can coexist with better geographic access for residents. 
\citet*{qin2026feedback} models the feedback between retail entry and population density and finds a stronger standardized association with resident population for local FRS than for local FSS. 

This paper asks how households' choice between home cooking and dining out in turn shapes the geography of jobs and residences.
Specifically, this paper links entry in both markets through a single pair of bounds on each household's physical food consumption.
As long as the household remains at a fixed minimum or cap, each additional unit of restaurant food displaces one unit of groceries.
This substitution shifts preparation from the home to a restaurant and can redirect local demand for labor and land even at constant food intake.
This paper also shows when the mix of firms can change without a first-order shift in where people live and work.

Section~\ref{sec:model} defines the economy and its resource closure. 
Section~\ref{sec:analysis} derives the conditional local response. 
Section~\ref{sec:numerical} presents the finite equilibrium comparisons. 
The appendices provide proofs and details of the numerical analysis.

\section{A city with two food markets}\label{sec:model}

\subsection{Space, households, and food bundles}

The city contains a finite set of locations $\mathcal{J} = \{ 1, \ldots, J \}$. 
Location $j$ has a land endowment of $\bar{T}_j > 0$ and a geographic center at $(a_j, b_j)$.
Distance between $j$ and $k$ is Manhattan distance: $d_{jk} = | a_j - a_k | + | b_j - b_k |$. 
Each location can accommodate housing and general production alongside both food markets.
No land-use zone or business district is imposed. 

Residents have fixed skills. 
Let $h$ index a skill type, $M_h$ the population of that type, and $N = \sum_h M_h$ the city population. 
Consider a resident $i = (h, r, j)$ of skill type $h$ who lives at $r$ and works at $j$. 
Each worker supplies one unit of labor, earns the wage $w_j(h)$ at work, and pays the unit land rent $R_r$ at home. 
Wages and rents are endogenously determined in equilibrium. 

The household can buy groceries or restaurant meals at any location $k$. 
Let $s \in \{ \mathrm{FRS}, \mathrm{FSS} \}$ index the two channels.
Retailers provide food material, while restaurants additionally provide food preparation and cooking services. 
Each firm offers one differentiated variety. 
At $k$, the varieties available in channel $s$ form a continuum indexed by $\omega$, with set $\Omega_{sk}$ and measure $\nu_{sk}$. 
Household $i$ buys $q_{i, s, k, \omega}$ units of a variety of quality $z_{s, k, \omega}$. 

Firms form a finite number of groups indexed by $a$.
Firms in group $a$ share a channel $s(a)$, a location $k(a)$, and a production technology.
For example, in the benchmark all restaurants in the same cell form one group, although each offers its own variety. 
Entry determines $n_a$, the measure under $\nu_{sk}$ of the operating varieties that belong to group $a$. 
For each household $i = (h, r, j)$, sum its purchases across sellers to obtain its food quantity in channel $s$, then add the two channels:
\begin{equation}\label{eq:food}
    Q_{i, s} = \sum_k \int_{\Omega_{sk}} q_{i, s, k, \omega} \, d\nu_{sk}(\omega),
    \qquad
    Q_i = Q_{i, \mathrm{FRS}} + Q_{i, \mathrm{FSS}}.
\end{equation}
The household also values the services $B_{i, s}$ bundled with its purchases in channel $s$.
Replacing one unit of groceries with one unit of restaurant food keeps $Q_i$ fixed while changing the services received.
Within either channel, services also depend on the quality and mix of varieties purchased.

Let $c_i$ denote general consumption, $c_i^{\mathrm{housing}}$ housing, and $\ell_i$ leisure.
Given $(r, j)$, household $i$ chooses these quantities jointly with its food purchases to maximize
\begin{equation}\label{eq:utility}
  u_h = u_h(c_i, Q_i, B_{i, \mathrm{FRS}}, B_{i, \mathrm{FSS}}, c_i^{\mathrm{housing}}, \ell_i). 
\end{equation}
A unit from either source contributes equally to $Q_i$, but the household can value the two services differently.
Income consists of the wage $w_j(h)$ and nonlabor income $g_h$ in Equation~\eqref{eq:ownership}.
Each worker has $\bar{\ell}$ units of time outside work. Commuting costs $m^{\mathrm{commute}}_{rj}$ in money and $\tau^{\mathrm{commute}}_{rj}$ in time per period. 

Buying one unit at $k$ in channel $s$ costs the posted price $p_{s, k, \omega}$ plus $m_s(r, j, k)$ in travel expenses and takes $\tau_s^{\mathrm{access}}(r, j, k)$ units of access time.
Each retail unit also requires $\tau^{\mathrm{prep}}$ units of preparation and cleaning at home.
Each household $i$ faces its own money budget, time budget, and food quantity constraint:
\begin{equation}\label{eq:household}
    \begin{aligned}
        c_i + R_r c_i^{\mathrm{housing}}
        + \sum_{s, k} \int_{\Omega_{sk}}
            [p_{s, k, \omega} + m_s(r, j, k)] q_{i, s, k, \omega} \, d\nu_{sk}
        & \leq w_j(h) + g_h - m^{\mathrm{commute}}_{rj}, \\
        \ell_i + \tau^{\mathrm{prep}} Q_{i, \mathrm{FRS}}
        + \sum_{s, k} \int_{\Omega_{sk}}
            \tau_s^{\mathrm{access}}(r, j, k) q_{i, s, k, \omega} \, d\nu_{sk}
        & \leq \bar{\ell} - \tau^{\mathrm{commute}}_{rj}, \\
        Q_{\min} & \leq Q_i \leq Q_{\max}.
    \end{aligned}
\end{equation}
The minimum requirement $Q_{\min}$ and the satiation cap $Q_{\max}$ are common across households. 
Each household must satisfy the bounds on its own, using either channel or both. 
In the simulated city, food access depends on the store's Manhattan distances from home and work. 
Retail gives these distances weights of $0.75$ and $0.25$ for home and work, respectively, while restaurants reverse these weights. 
Thus, a meal at work ($k = j$) has an effective distance of $0.25d_{rj}$, and the worker incurs the usual commute. 
A restaurant along the way enters through the same two distances. 
Appendix~\ref{app:functions} gives the cost coefficients. 

\subsection{Firms, entry, and ownership}

The general good trades within the city at price one. 
Superscript $0$ denotes general-good production.
At $j$, the general sector produces $F_j^0(\mathbf{L}_j^0, T_j^0, \bar{K}_j)$ using labor $\mathbf{L}_j^0 = (L_{hj}^0)_h$, land $T_j^0$, and fixed capital $\bar{K}_j$.
At positive inputs, the marginal product of each skill equals its wage, and the marginal product of land equals rent: 
\begin{equation*}
  \frac{\partial F_j^0}{\partial L_{hj}^0} = w_j(h), \qquad \frac{\partial F_j^0}{\partial T_j^0} = R_j.
\end{equation*}
For an unused input, the marginal product cannot exceed the input price.
The residual $F_j^0 - \sum_h w_j(h) L^0_{hj} - R_j T_j^0$ accrues to fixed capital.
A food firm chooses its location, price $p$, and quality $z$.
To supply its sales volume $y$, it hires labor and rents space at that location.
For a firm in group $a$ at $j$, write $C_a(y, z, \mathbf{w}_j, R_j)$ for the cost of supplying quantity $y$ at quality $z$ given the wage vector $\mathbf{w}_j = (w_j(h))_h$ and rent $R_j$.
Both channels use the same tradable input for the food itself. 
Delivering $y$ units of groceries or restaurant meals uses $\kappa y$ units of the general good, where $\kappa > 0$. 
Retailing the groceries or preparing and serving the meals also requires labor and land where the firm operates. 

Under monopolistic competition, a single firm takes household multipliers and rival strategies as given. 
At price $p$ and quality $z$, its sales are $y_a = D_a(p, z)$.
It chooses $p$ and $z$ to maximize $p y_a - C_a(y_a, z, \mathbf{w}_j, R_j)$.
Let $L_{ha}$ and $T_a$ denote the labor of skill $h$ and the land used by one such firm.
Let $\Pi_a$ be the economic profit a firm in group $a$ would earn at that optimum, including its fixed operating costs. 
Free entry requires 
\begin{equation}\label{eq:entry}
 n_a \geq 0, \qquad \Pi_a \leq 0, \qquad n_a \Pi_a = 0. 
\end{equation}
Summing Equation~\eqref{eq:entry} across groups gives zero aggregate food-sector profit: $\sum_a n_a \Pi_a = 0$.

Residents receive income from land and fixed capital. 
Total land rent is $\mathcal{L} = \sum_k R_k \bar{T}_k$. 
External owners receive a fixed fraction $\delta \in [0, 1]$ of rent at each location.
Skill group $h$ receives the fraction $\vartheta_h$ of the rent retained by residents, with $\sum_h \vartheta_h = 1$.
Residents share fixed-capital income $\mathcal{K}$ equally. 
At a free-entry equilibrium, nonlabor income per resident of type $h$ is 
\begin{equation}\label{eq:ownership}
 g_h = \frac{\vartheta_h}{M_h}(1 - \delta)\mathcal{L} + \frac{\mathcal{K}}{N}. 
\end{equation}
External owners use their rent income to buy the city's general good for consumption elsewhere. 
These purchases are the city's exports, $X = \delta \mathcal{L}$. 

\subsection{Location choice and equilibrium}

Write $V_h(r, j)$ for the maximized utility of type $(h, r, j)$, before location shocks.
Independent type-I extreme-value shocks across pairs of residences and workplaces, with fixed scale $\sigma_h > 0$, yield the joint probabilities
\begin{equation}\label{eq:choice}
    \pi_h(r, j) = \frac{\exp(V_h(r, j) / \sigma_h)}
        {\sum_{r', j'} \exp(V_h(r', j') / \sigma_h)}.
\end{equation}
For a given utility difference, a larger $\sigma_h$ brings the odds of choosing one pair over the other closer to one.
Summing the probabilities in Equation~\eqref{eq:choice} gives residential population $N_r$ at $r$ and employment $E_{hj}$ of skill $h$ at $j$:
\begin{equation}\label{eq:population_employment}
    N_r = \sum_h M_h \sum_j \pi_h(r, j), \qquad
    E_{hj} = M_h \sum_r \pi_h(r, j).
\end{equation}
For a worker of skill $h$ living at $r$, let $\alpha_h(j \mid r)$ be the probability of working at $j$. 
Let an inclusive value $I_h(r)$ measure how attractive it is to live at $r$ when the worker can choose among all workplaces. 
Equation~\eqref{eq:choice} gives
\begin{equation*}
    \alpha_h(j \mid r) = \frac{\pi_h(r, j)}{\sum_k \pi_h(r, k)}, \qquad
    I_h(r) = \sigma_h \log \sum_j \exp \left( \frac{V_h(r, j)}{\sigma_h} \right). 
\end{equation*}

Let $T_j^{\mathrm{housing}}$ denote the total housing demand of residents at $j$.
Labor markets clear by skill and workplace, and all uses compete for local land:
\begin{equation}\label{eq:markets}
\begin{aligned}
 L_{hj}^0 + \sum_{a \mid k(a) = j} n_a L_{ha} & = E_{hj}, \\
 T_j^0 + T_j^{\mathrm{housing}} + \sum_{a \mid k(a) = j} n_a T_a & \leq \bar{T}_j, \\
 R_j \geq 0, \qquad R_j \left( \bar{T}_j - T_j^0 - T_j^{\mathrm{housing}} - \sum_{a \mid k(a) = j} n_a T_a \right) & = 0.
\end{aligned}
\end{equation}
Every food variety sells its demanded quantity. 
There are $b_i = M_h \pi_h(r, j)$ residents in group $i = (h, r, j)$. 
Weighting each household's consumption by $b_i$ gives citywide demand. 
With total general output $Y^0 = \sum_j F_j^0$, goods accounting requires 
\begin{equation}\label{eq:resources}
    \begin{aligned}
        Y^0 & = \sum_i b_i c_i + \kappa \sum_a n_a y_a
            + \sum_i b_i m^{\mathrm{commute}}_{rj} \\
            & \quad + \sum_i b_i \sum_{s, k} \int_{\Omega_{sk}}
                m_s(r, j, k) q_{i, s, k, \omega} \, d\nu_{sk} + X, \\
        \sum_a n_a y_a & = \sum_i b_i Q_i, \qquad X = \delta \mathcal{L}.
    \end{aligned}
\end{equation}
The food input enters once, as $\kappa \sum_i b_i Q_i$. 
Resident food-expenditure shares use actual resident income, excluding external rents and exports. 

In equilibrium, households maximize utility and firms maximize profit at the prevailing prices and incomes.
Location choices and firm entry must be consistent with these decisions.
The resulting allocation, prices, and ownership incomes must satisfy Equations~\eqref{eq:entry} to \eqref{eq:resources}.
Some groups of firms may be inactive, and some land may remain unused.
Section~\ref{sec:numerical} specifies the utility and production functions used in the simulations.

\section{Food demand and local spatial feedback}\label{sec:analysis}

A household can respond to a food requirement by switching between groceries and prepared meals. 
Where people choose to live and work hence depends on how entry affects local food access and factor prices.
The analysis first holds market conditions fixed to isolate the household response and then allows markets to adjust.

\subsection{Household restrictions and their direct effects}

To compare groceries with a restaurant meal, a household values the time spent on travel and home preparation. 
For a given home and workplace $(r, j)$, this value follows from maximizing utility in Equation~\eqref{eq:utility} subject to Equation~\eqref{eq:household}. 

Assume that the feasible set is convex and contains a bundle that meets the food requirement with money and time to spare.
Utility is continuous and strictly concave in the household's choices.
It increases with general consumption and housing and is twice continuously differentiable on the relevant interior.

For household $i = (h, r, j)$, let $\lambda_i$ and $\eta_i$ denote the positive shadow values of money and time. 
The nonnegative multipliers $\mu_{L, i}$ and $\mu_{U, i}$ correspond to its minimum and cap. 
The household maximizes over nonnegative choices, with $Q_i$ and the services $B_{i, s}$ determined by its purchases.
Its Lagrangian is
\begin{equation*}
    \begin{aligned}
        \mathscr{L}_i
        & = u_h(c_i, Q_i, B_{i, \mathrm{FRS}}, B_{i, \mathrm{FSS}}, c_i^{\mathrm{housing}}, \ell_i) \\
        & \quad + \lambda_i \Bigl[
            w_j(h) + g_h - m^{\mathrm{commute}}_{rj} - c_i - R_r c_i^{\mathrm{housing}} - \sum_{s, k} \int_{\Omega_{sk}}
            [p_{s, k, \omega} + m_s(r, j, k)] q_{i, s, k, \omega} \, d\nu_{sk}(\omega)
            \Bigr] \\
        & \quad + \eta_i \Bigl[
            \bar{\ell} - \tau^{\mathrm{commute}}_{rj} - \ell_i
            - \tau^{\mathrm{prep}} Q_{i, \mathrm{FRS}} - \sum_{s, k} \int_{\Omega_{sk}}
            \tau_s^{\mathrm{access}}(r, j, k) q_{i, s, k, \omega} \, d\nu_{sk}(\omega)
            \Bigr] \\
        & \quad + \mu_{L, i} (Q_i - Q_{\min}) + \mu_{U, i} (Q_{\max} - Q_i).
    \end{aligned}
\end{equation*}
The money and time budgets both bind because their multipliers are positive.
By Equation~\eqref{eq:food}, an extra unit from either channel increases $Q_i - Q_{\min}$ by one and reduces $Q_{\max} - Q_i$ by one. 
This explains the opposite signs of the two multipliers below. 

For a continuum of varieties, the purchase derivative is taken per unit of variety measure.
For almost every variety purchased in positive quantity, the derivative of $\mathscr{L}_i$ with respect to $q_{i, s, k, \omega}$ is zero.
Together with complementary slackness, this gives the Karush-Kuhn-Tucker (KKT) conditions
\begin{equation}\label{eq:kkt}
    \begin{aligned}
        \frac{d u_h}{d q_{i, s, k, \omega}} + \mu_{L, i} - \mu_{U, i}
        & = \lambda_i [p_{s, k, \omega} + m_s(r, j, k)] \\
        & \quad + \eta_i [\tau_s^{\mathrm{access}}(r, j, k)
            + \mathbf{1}_{\{ s = \mathrm{FRS} \}} \tau^{\mathrm{prep}}], \\
        \mu_{L, i} (Q_i - Q_{\min}) & = 0, \qquad
        \mu_{U, i} (Q_{\max} - Q_i) = 0.
    \end{aligned}
\end{equation}
The indicator equals one for groceries and zero for restaurant meals.
The purchase derivative includes the utility from both the food and its bundled services.
The right side values the money and time spent acquiring that unit, including preparation time for groceries.
At zero purchases, the marginal benefit on the left cannot exceed this cost.
For positive general consumption, housing, and leisure, the respective marginal utilities satisfy
\begin{equation*}
    \frac{\partial u_h}{\partial c_i} = \lambda_i, \qquad
    \frac{\partial u_h}{\partial c_i^{\mathrm{housing}}} = \lambda_i R_r, \qquad
    \frac{\partial u_h}{\partial \ell_i} = \eta_i.
\end{equation*}
Thus $\eta_i / \lambda_i$ is the household's value of one unit of time in money.

\paragraph{Substitution at a fixed food quantity.}
Suppose income or food prices change slightly while the household remains at a fixed minimum or cap. 
Since $Q_i$ stays at that bound, Equation~\eqref{eq:food} implies 
\begin{equation*}
    dQ_i = dQ_{i, \mathrm{FRS}} + dQ_{i, \mathrm{FSS}} = 0,
    \qquad
    dQ_{i, \mathrm{FRS}} = -dQ_{i, \mathrm{FSS}}. 
\end{equation*}
Any increase in restaurant food must then displace an equal quantity of groceries. 
The household can still change the mix and quality of its purchases.
Both spending and preparation time can therefore change.
Between the bounds, total quantity can also change. 
If the binding limit itself changes and continues to bind, $dQ_i = dQ_{\min}$ at the minimum and $dQ_i = dQ_{\max}$ at the cap. 

\paragraph{Direct effects on location values.}
Isolate the effect of the bound itself on the relative appeal of different pairs $(r, j)$.
For each pair, change one food bound and let the household reoptimize under Equation~\eqref{eq:household}.
The household faces the same income and rent as before.
Each seller continues to offer the same varieties at the same prices and qualities.
Travel and preparation costs also stay fixed.
Where $V_h(r, j)$ is differentiable, the envelope theorem gives the direct effects 
\begin{equation}\label{eq:envelope}
    \frac{\partial V_h(r, j)}{\partial Q_{\min}} = -\mu_{L, i}, \qquad
    \frac{\partial V_h(r, j)}{\partial Q_{\max}} = \mu_{U, i}. 
\end{equation}
Suppose the minimum has a positive shadow cost at one pair $(r, j)$ and is slack at another.
A small increase in the minimum lowers the value of the first pair and leaves the second unchanged at current prices and incomes. 
Once markets adjust, even the second pair can lose value if food prices rise. 
Relaxing the cap directly benefits households that would prefer to eat more. 

A resident of $r$ faces different wages, commuting costs, and food options across workplaces.
Differentiating the residential value $I_h(r)$ with respect to the minimum gives 
\begin{equation*}
    \frac{\partial I_h(r)}{\partial Q_{\min}}
    = \sum_j \alpha_h(j \mid r) \frac{\partial V_h(r, j)}{\partial Q_{\min}}. 
\end{equation*}
Thus, the loss from a higher minimum is an average across workplaces, weighted by the probability of working at each one given residence $r$. 
The same weights apply to the cap. 
Appendix~\ref{app:proofs} derives these results. 

\subsection{From food purchases to residential and workplace choices}

A shift toward groceries changes where firms enter and how much labor and land they demand.
The resulting changes in food options, wages, and rents can reinforce or offset the direct effects in Equation~\eqref{eq:envelope}.

For workers of skill $h$, the odds of choosing one pair $(r, j)$ over another depend only on the utility difference between the two pairs.
By Equation~\eqref{eq:choice},
\begin{equation*}
    \sigma_h \log \frac{\pi_h(r, j)}{\pi_h(r', j')}
    = V_h(r, j) - V_h(r', j'). 
\end{equation*}
For example, a fall in rent can compensate residents for the loss of a nearby restaurant, leaving their neighborhood as attractive as before relative to other locations. 

To isolate the incentive to relocate before any move changes firms' customer bases, hold the shares $\pi_h(r, j)$ fixed as a food bound changes slightly.
Households revise their purchases as firms adjust prices and quality.
Wages and rents clear local factor markets, and entry restores zero profit for active firms.
If the resulting values $V_h(r, j)$ preserve all utility differences within each skill group, Equation~\eqref{eq:choice} reproduces the original shares.

\begin{proposition}[Food demand and location choices]\label{prop:ge}
    Consider a small change in one food bound, holding the other fixed.
    Suppose the following conditions hold locally.
    \begin{enumerate}
        \setlength{\itemsep}{0pt}
        \item Each household can afford the food requirement at every pair $(r, j)$ with time and money to spare.
        Household and firm optima and the market equations are continuously differentiable in the relevant variables.
        Any artificial bounds on firm strategies are slack.
        \item The binding constraints and active groups of firms remain unchanged, with strict complementarity.
        In particular, each binding food constraint has a positive multiplier and each inactive group has strictly negative potential profit.
        \item Take the general good as numeraire and omit one redundant share per skill group.
        Each of the following three steps has a nonsingular Jacobian with respect to the unknowns at that step.
        First, solve for market outcomes at given location shares and firm masses.
        Second, solve the zero-profit equations for active firm masses, allowing markets to adjust at given shares.
        Third, find shares that satisfy Equation~\eqref{eq:choice} after markets and entry adjust.
    \end{enumerate}
    Hold the original location shares fixed and let markets and entry adjust to the change in the bound.
    Equilibrium shares are unchanged to first order if and only if this calculation gives the same first-order change in $V_h(r, j)$ for every pair $(r, j)$ within each skill group.
\end{proposition}

The common change can differ across skills, and the mass of firms in each active group can rise or fall.
If some pairs gain relative to others within a skill group, households redistribute across pairs, changing firms' customer bases and hence entry.
Appendix~\ref{app:local-system} derives this feedback from Section~\ref{sec:model}.

\section{Food markets and spatial allocation in an illustrative city}\label{sec:numerical}

\subsection{A fixed city and four food-demand regimes}

The benchmark city (V1) has one retail technology and one restaurant technology.
Its $11 \times 11$ equal cells tile $[-0.5, 2.5]^2$. 
Low- and high-skill populations are 1.2 and 0.8. 
The extension (HV2) adds a second restaurant technology.
Within each specification in Table~\ref{tab:regimes}, only the food bounds vary across regimes.

\begin{table}[htbp]\centering\small
\caption{City specifications and food-quantity regimes}\label{tab:regimes}
\begin{tabular}{llcc}\toprule
Specification & Label & \multicolumn{2}{c}{Restaurant technologies}\\\midrule
Benchmark & V1 & \multicolumn{2}{c}{One}\\
Extension & HV2 & \multicolumn{2}{c}{Two}\\\midrule
Regime & Label & Minimum & Cap\\\midrule
No bounds & M0 & None & None\\
Minimum only & M1 & 0.45 & None\\
Cap only & M2 & None & 0.62\\
Both bounds & M3 & 0.45 & 0.62\\\bottomrule
\end{tabular}
\par\smallskip
\begin{minipage}{\linewidth}\footnotesize
\textit{Notes.} Each bound applies to a household's total physical food purchases across both channels.
\end{minipage}
\end{table}

In the numerical specification, varieties within each group $a$ have the same price and quality and enter preferences symmetrically. 
Accordingly, household $i$ buys the same quantity $q_{ia}$ of each variety in that group. 
Its integral of purchases over the group equals $n_a q_{ia}$ exactly. 
Summing these contributions gives $Q_i$ in the numerical utility function 
\begin{align}
    U_i & = 0.78 b_{0.5}(c_i) + 0.44 \log c_i^{\mathrm{housing}} + 0.25 \log \ell_i
        + 0.12 b_2(Q_i) + 2 \sum_a n_a \beta_{s(a)} \sqrt{z_a q_{ia}},
        \nonumber \\
    Q_i & = \sum_a n_a q_{ia}, \qquad
    b_\rho(v) = \frac{v^{1 - \rho} - 1}{1 - \rho} \quad (\rho \ne 1).
    \label{eq:numeric_utility}
\end{align}
The function $b_\rho$ exhibits constant relative risk aversion (CRRA) with coefficient $\rho$.
Its continuous limit at $\rho = 1$ is $b_1(v) = \log v$.
Housing and leisure remain logarithmic.
FSS uses $\beta_{\mathrm{FSS}} = 0.176$ and FRS $\beta_{\mathrm{FRS}} = 0.13$. 
The two-technology extension preserves the same FSS weight for both technologies within a common service sum. 
For the direct CRRA components, the elasticities of marginal utility are $-2$ for physical food and $-0.5$ for general consumption. 
Thus, the specification permits the two demands to respond differently to income and prices, without imposing an expenditure share. 
The minimum constrains physical food consumption directly.

Competitive general production is
\begin{equation}
    F_j^0 = 2.3 (L^0_{Lj})^{0.24} (L^0_{Hj})^{0.48}
        (T^0_j)^{0.14} \bar{K}_j^{0.14}.
 \label{eq:numeric_production}
\end{equation}
The subscripts $L$ and $H$ in this production function identify low- and high-skill labor. 
The two skills are distinct productive inputs, with wages determined by their marginal products. 
Fixed capital receives the residual. 
Each cell's endowments are $1.4 / J$ units of land and $2 / J$ of capital. 
Nonwork time is one, and $\sigma_h = 0.22$ for both skill groups. 
Unit food-content cost is 0.26 and fixed FRS preparation time is 0.05 per unit. 
External owners receive half of land income under Section~\ref{sec:model}'s closure. 
Appendix~\ref{app:functions} supplies all enterprise coefficients, units, and distance-cost conventions. 
These values specify an illustrative economy without empirical calibration. 

Without either bound, mean consumption is $0.488$ per person, already within the interval $[0.45, 0.62]$. 
Individual consumption ranges from $0.346$ to $0.669$. 
The minimum binds for 60\% of residents when imposed alone, and the cap binds for 22.92\% when imposed alone. 
With both bounds, 60\% reach the minimum, 31.39\% reach the cap, and 8.61\% consume strictly between them. Appendix~\ref{app:algorithm} documents equilibrium checks. 

\begin{table}[htbp]\centering\small
\caption{Household spending and labor markets in the model and selected cities}\label{tab:cities}
\setlength{\tabcolsep}{4pt}
\begin{tabular*}{\linewidth}{@{\extracolsep{\fill}}lrrrrrr@{}}
\toprule
\multicolumn{7}{l}{\textit{A. Food expenditure shares (\%)}} \\
 & M0 & M3 & New York & Philadelphia & Hong Kong & Singapore \\
\midrule
Food / total & 34.2 & 33.9 & 12.8 & 12.2 & 26.8 & 24.0 \\
Meals away / total & 7.2 & 3.0 & 4.8 & 5.1 & 16.7 & 16.3 \\
Meals away / food & 20.9 & 8.8 & 37.6 & 41.6 & 62.2 & 67.9 \\
\midrule
\multicolumn{7}{l}{\textit{B. Housing, employment, and wages}} \\
\multicolumn{3}{l}{} & M0 & M3 & New York & Philadelphia \\
\midrule
\multicolumn{3}{l}{Shelter / total expenditure (\%)} & 28.0 & 28.0 & 25.9 & 19.7 \\
\multicolumn{3}{l}{Rent / total expenditure (\%)} & 28.0 & 28.0 & 11.1 & 4.5 \\
\multicolumn{3}{l}{Food service / all jobs (\%)} & 6.1 & 2.5 & 6.7 & 7.6 \\
\multicolumn{3}{l}{Employed / labor force (\%)} & 100.0 & 100.0 & 95.6 & 96.0 \\
\multicolumn{3}{l}{Mean wage / median wage} & 1.59 & 1.56 & 1.37 & 1.33 \\
\bottomrule
\end{tabular*}
\par\smallskip
\begin{minipage}{\linewidth}\footnotesize
\textit{Notes.} M0 has no food bounds and M3 has both.
Model food spending uses posted prices, with travel included only in total expenditure.
For the United States (U.S.), the Bureau of Labor Statistics (BLS) reports mean household outlays in the
\href{https://www.bls.gov/cex/tables/geographic/mean/cu-msa-northeast-2-year-average-2021-2022.pdf}{2021 to 2022 Consumer Expenditure Surveys, Table 3004}.
The other spending shares use mean outlays from
\href{https://www.censtatd.gov.hk/en/web_table.html?id=140-09005}{Hong Kong's 2019/20 Household Expenditure Survey, Table 140-09005} and
\href{https://www.singstat.gov.sg/files/a8aac6d0-0250-4804-bfb0-3712695cdf24.pdf}{Singapore's 2023 Household Expenditure Survey, Charts 1.1, 1.18 and 1.19}.
Meals away include takeaway food in Hong Kong and food and beverage serving services in Singapore.
Survey years, housing conventions, and coverage differ.
All model households pay rent.
U.S. shelter includes owner costs, and rent averages over all households.
Model restaurant jobs include all employees.
The U.S. proxy covers food preparation and serving occupations across industries.
Occupations and hourly wages use May 2022 BLS estimates for
\href{https://www.bls.gov/oes/2022/may/oes_35620.htm}{New York} and
\href{https://www.bls.gov/oes/2022/may/oes_37980.htm}{Philadelphia}.
Employment uses \href{https://www.bls.gov/lau/large-metro-annual-unemployment-rates.htm}{2022 BLS metropolitan unemployment rates}.
\end{minipage}
\end{table}

Table~\ref{tab:cities} compares the no-bound and both-bound equilibria with cities that report food spending at home and away separately.
New York and Philadelphia also have housing, occupation, and wage statistics from the same statistical agency.
The model devotes more of the budget to food than any of the four cities, yet a smaller fraction of food spending goes to restaurants.
Adding both bounds widens the latter gap as the restaurant share of food spending falls from 20.9\% in M0 to 8.8\% in M3.
Only the no-bound model comes close to the U.S. food-service employment shares.
Full employment is imposed, and none of these statistics was used to set parameters.

\subsection{Consumption composition, entry and factor demand}

The minimum increases grocery purchases directly, but most of the decline in restaurant sales occurs as markets adjust.
The first calculation isolates the household response by imposing the minimum at M0 market conditions and location shares.
All low-skill households reach the minimum.
Their initial average cost per physical unit is 0.86 for groceries and 1.23 for restaurant food.
The calculation includes travel expenses and values time at $\eta_i / \lambda_i$.
Even after allowing for preparation time, groceries are the cheaper way to meet the requirement.
Retail purchases rise by 7.54\%, while restaurant purchases fall by less than 0.01\%.

At the original prices and qualities, the extra sales make retail profitable in all 101 cells with stores.
Entry lets households spread a given quantity of groceries over more varieties.
Because service utility in Equation~\eqref{eq:numeric_utility} is concave in purchases of each variety, this raises the value of buying groceries.
Next, replace only the mass of retail varieties in each cell with its minimum-only value, retaining the minimum and all other M0 market conditions.
Restaurant purchases now fall by 5.84\% relative to M0, and the original restaurant price and quality yield losses in all 69 cells with restaurants.
The losses create pressure to exit, although firms can also change their prices and quality.

\begin{figure}[!htbp]
\centering
\includegraphics[width=\linewidth]{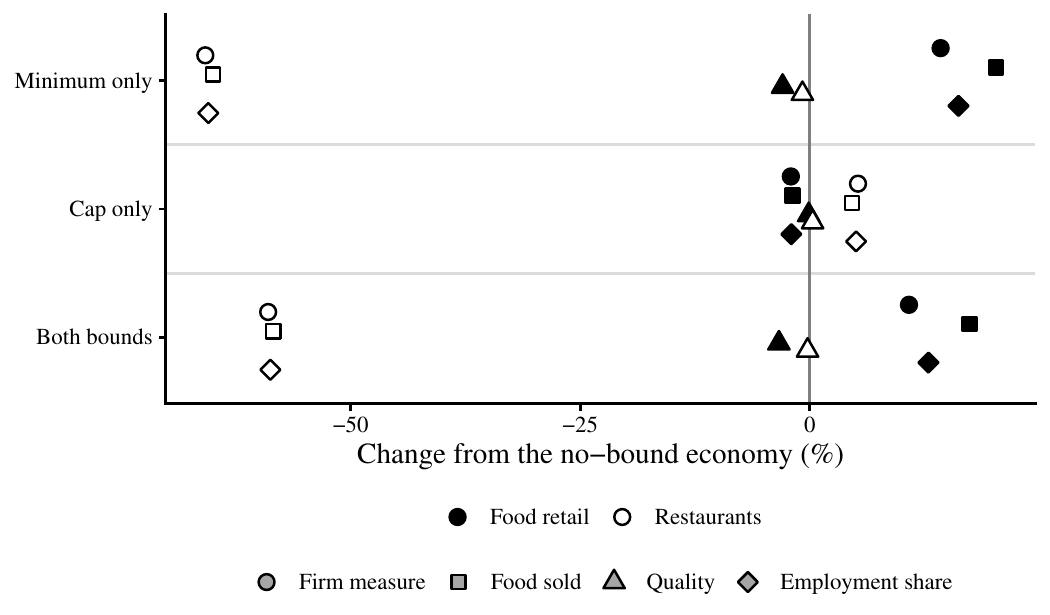}
\caption{Sectoral changes relative to the no-bound equilibrium.
Marker shape identifies the outcome.
Filled markers denote retail and open markers denote restaurants.
Each value is a percentage change from the same sector's reference value.
Quality is weighted by physical sales.}

\label{fig:paper-economic}
\end{figure}

Figure~\ref{fig:paper-economic} reports the full equilibrium responses.
Each firm supplies one variety, so summing $n_a$ across a sector gives a continuous measure of variety.
With the minimum, retail variety expands by 14.2\% within the same 101 cells, whereas restaurant variety contracts by 65.8\% and the number of cells with restaurants falls from 69 to 37. 
Restaurant sales fall by 65.0\% even though sales per operating variety rise by 2.5\%.
Exit reduces the range of restaurant meals available to households, reinforcing the initial shift toward groceries.

The change in employment combines the labor needed to operate each variety with the labor needed to serve its customers as shown in Table~\ref{tab:paper-v1-tech}. 
Retail sales rise by 20.3\%. 
Additional varieties account for 1.50 percentage points of city employment and higher total variable labor demand adds 2.10 points. 
Retail's share hence rises from 22.23\% to 25.83\%. 
Restaurants lose 2.16 points in fixed labor and 1.85 in variable labor, reducing their share from 6.12\% to 2.11\%. 
Retail expansion thus absorbs most of the labor and land released by restaurants. 
The two sectors' combined shares of city employment and land fall by only 0.41 and 0.18 percentage points, respectively. 

The cap reverses the direction of the retail response.
At M0 market conditions, the cap binds for a subset of high-skill households and reduces aggregate purchases by 0.79\% in retail and 0.34\% in restaurants. 
Retailers would incur losses in all 101 cells at their original strategies. 
With fewer grocery varieties, restaurant meals become relatively more attractive. 
With the cap still in place, the next calculation changes only the mass of retail varieties in each cell to its M2 value.
Restaurant purchases rise to 0.65\% above M0, and the original restaurant strategies become profitable in all 69 cells. 
In equilibrium, restaurant sales rise by 4.59\% and the mass of restaurants rises by 5.25\%. 

The extra entry spreads sales across more varieties.
At a given price and fixed household multipliers, demand for each variety is proportional to its quality by Equations~\eqref{eq:kkt} and \eqref{eq:numeric_utility}. 
A 1\% increase in quality hence raises revenue and processing costs by 1\%, quality costs by 3\%, and throughput costs by 2\% to first order (Table~\ref{tab:paper-v1-tech}). 
At the quality optimum, the marginal revenue gain covers these marginal costs. 
Together with zero profit, this implies that fixed cost equals twice the quality cost plus the throughput cost. 
At given input prices, lower sales per variety then imply higher quality. 
Using the original restaurant locations and sales weights, sales per variety fall by 0.46\% on average and quality rises by 0.22\%. 
Including the shift in sales across locations, quality rises by 0.30\%. 

Adding the cap to the minimum produces the same reversal.
At minimum-only market conditions, the cap reduces restaurant purchases by 0.59\%.
Allowing retail variety alone to adjust to its level under both bounds puts purchases 1.04\% above the minimum-only level.
Restaurant variety remains 59.0\% below M0, compared with 65.8\% under the minimum alone.
The shift in spending largely cancels across sectors.
For example, under the minimum the grocery share of gross income rises from 27.07\% to 31.81\% while the restaurant share falls from 7.17\% to 2.49\%.
Together they account for 33.90\% to 34.30\% of gross income across the four equilibria.

\subsection{Residential and employment concentration}

Using the counts in Equation~\eqref{eq:population_employment}, the share of residents living at $r$ is $N_r / N$ and the share of jobs located at $j$ is $\sum_h E_{hj} / N$.
For either distribution, let $s_k$ be the share in cell $k$.
Multiplying the Herfindahl-Hirschman index (HHI) by the number of cells gives $I = J \sum_k s_k^2$.
This concentration index equals one under uniform shares and rises with concentration.
The reallocation measure $\frac{1}{2} \sum_k | s'_k - s_k |$ gives the minimum share that must change cells to move between two distributions.
It can be positive even when concentration barely changes.

With the minimum alone, restaurant activity contracts sharply, yet the reallocation measures are only 0.1134\% for residents and 0.1605\% for jobs.
Both concentration indices decline. With the cap alone, residential concentration rises by $3.41 \times 10^{-5}$ and employment concentration falls by $2.56 \times 10^{-4}$. These responses have opposite signs and are small relative to their initial levels shown in Table~\ref{tab:paper-spatial}. 

\begin{table}[!htbp]
\centering
\caption{Spatial reallocation and sources of changes in concentration}\label{tab:paper-spatial}
\small
\begin{tabular*}{\linewidth}{@{\extracolsep{\fill}}lrrrr@{}}
\toprule
\multicolumn{5}{l}{\textit{A. Equilibrium distributions on the $11 \times 11$ grid}} \\
 & \multicolumn{2}{c}{Residential population} & \multicolumn{2}{c}{Employment} \\
\cmidrule(lr){2-3}\cmidrule(lr){4-5}
State & $I$ & Reallocation (\%) & $I$ & Reallocation (\%) \\
\midrule
No bounds & 1.000580 & 0.0000 & 1.017730 & 0.0000 \\
Minimum only & 1.000490 & 0.1134 & 1.016772 & 0.1605 \\
Cap only & 1.000614 & 0.0349 & 1.017474 & 0.0430 \\
Both bounds & 1.000530 & 0.0672 & 1.016471 & 0.2084 \\
\bottomrule
\end{tabular*}
\par\medskip
\begin{tabular*}{\linewidth}{@{\extracolsep{\fill}}llrrrrr@{}}
\toprule
\multicolumn{7}{l}{\textit{B. Contributions to the change in concentration from M0 ($10^5 \times \Delta I$)}} \\
Distribution & State & Bounds & Food offers & Income & Rent & Total \\
\midrule
Residents & Minimum only & $-18.34$ & $-6.56$ & $1.94$ & $13.94$ & $-9.03$ \\
          & Cap only     & $1.51$ & $0.98$ & $0.06$ & $0.86$ & $3.41$ \\
          & Both bounds  & $-17.19$ & $-4.46$ & $1.69$ & $14.97$ & $-4.99$ \\
\addlinespace
Jobs & Minimum only & $164.89$ & $-181.73$ & $-73.58$ & $-5.40$ & $-95.81$ \\
     & Cap only     & $-6.59$ & $8.26$ & $-27.11$ & $-0.17$ & $-25.62$ \\
     & Both bounds  & $156.70$ & $-170.62$ & $-106.55$ & $-5.46$ & $-125.93$ \\
\bottomrule
\end{tabular*}
\par\smallskip
\begin{minipage}{\linewidth}\footnotesize
\textit{Notes.} Panel A reports the minimum redistribution across cells relative to M0, measured separately for residents and jobs.
Individual moves are unobserved.
Panel B averages the change from replacing each group of inputs over all 24 possible orders.
Food offers comprise the mass, price, and quality of varieties in each sector and cell.
Income includes workplace wages and nonlabor income.
Totals use unrounded indices and may differ from the sum of rounded entries.
\end{minipage}
\end{table}

Proposition~\ref{prop:ge} links location choices to differences in utility across pairs $(r, j)$.
To trace these differences from M0 to each new equilibrium, the decomposition replaces four groups of inputs to the household problem one at a time.
After each group takes its new equilibrium values, households reoptimize and Equations~\eqref{eq:choice} and \eqref{eq:population_employment} give the resulting distributions.
Averaging across orders allocates interactions among the four groups (Table~\ref{tab:paper-spatial}, Panel B).
The calculation requires markets to clear only at the two endpoints.
The contributions describe how households respond to the joint changes in this city and depend on how the inputs are grouped.

\begin{figure}[!htb]\centering
\includegraphics[width=\linewidth]{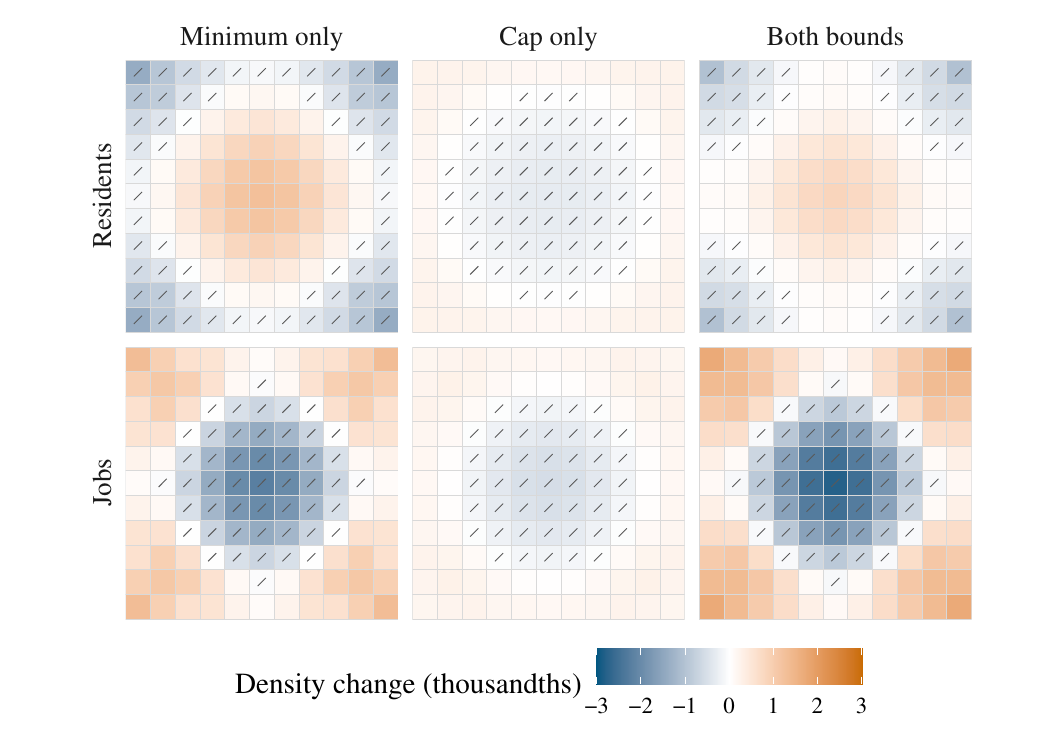}
\caption{Changes in residential and employment density relative to the no-bound equilibrium. Each column applies one food regime to the same city. Both rows share one zero-centered scale in thousandths of a person per unit of physical area. Diagonal marks indicate declines.}\label{fig:paper-density-change}
\end{figure}

Figure~\ref{fig:paper-density-change} shows that the minimum attracts residents toward the center even as residential concentration falls.
In the central square $[0.5, 1.5]^2$, low-skill residents initially buy 0.409 units of food on average, against 0.397 elsewhere.
Each boundary cell receives a weight equal to the fraction of its area inside the square.
Low-skill residents in the center spend less time commuting and less money reaching food sellers.
At the original market conditions, reaching 0.45 requires a smaller increase in purchases and costs them about half as much utility on average.
The center gains 0.050 percentage points of the city's population after markets adjust.
Across the grid, cells gaining residents initially have lower density than those losing residents (0.2156 versus 0.2252, weighted by the gains and losses).
These shifts narrow density differences.
The rent response offsets much of the decline in concentration attributable to the minimum.

The loss of restaurant jobs is especially important in the center.
Under the minimum, restaurants there lose 1.09 percentage points of city employment.
Central retail and general production gain 0.92 and 0.08 points, respectively.
The access technology in Equation~\eqref{eq:numeric_access} puts three times as much weight on proximity to work for restaurants as for groceries.
The loss of central restaurants thus matters particularly for workers who commute into the center.
The direct contribution of the minimum to employment concentration is positive, but changes in food offers and income more than offset it.
This reversal persists with both bounds.

The cap alone has a larger direct cost for high-skill residents in the center, whose initial purchases average 0.643 units against 0.621 elsewhere.
At M0 market conditions, 98.4\% of these central residents would face a binding cap, compared with 55.3\% outside the center.
The center loses residential share, and all four contributions to residential concentration are positive.
For jobs, the income response accounts for most of the decline in concentration, partly offset by the change in food offers.
Appendix~\ref{app:levels} gives density levels.

\paragraph{Sensitivity.}
Two small parameter changes have different consequences.
In the nine-cell economy, changing the general-good input per unit of food by $\pm1\%$ leaves the minimum-induced contraction in restaurant entry between 47.6\% and 50.5\%.
At both alternatives, the cap still raises residential concentration and lowers employment concentration.
Changing the preference weight on restaurant service by about $\pm2.3\%$, however, takes the no-bound economy from restaurant exit to substantial entry.
Table~\ref{tab:sensitivity} reports the levels and matched comparisons.
Appendix~\ref{app:local-validation} checks the local response formula against independently solved equilibria on the same grid size.

\section{Conclusion}\label{sec:conclusion}

When a household remains at a fixed food minimum or cap, each additional unit of restaurant food displaces one unit of groceries.
Moving food preparation from the home to a restaurant can therefore shift demand for local labor and land even when total food intake stays constant.
Proposition~\ref{prop:ge} shows when a small change in either bound alters where people live and work.
At the original location shares, entry and changes in factor prices can offset or reinforce the direct effect of the bound on household utility.
To first order, equilibrium shares remain unchanged if and only if the combined effect preserves utility differences across all combinations of home and workplace within each skill group.

In the simulated city, the minimum raises grocery purchases and encourages retail entry.
The wider range of groceries draws demand away from restaurants, reducing the mass of restaurant firms by 65.8\%.
Retail expansion absorbs most of the labor and land released by restaurants.
In the decomposition of employment concentration, changes in food supply and income more than offset the positive contribution of the minimum itself.
Both employment and residential concentration fall slightly in equilibrium.
The cap alone reduces retail variety and encourages restaurant entry.
Residents become slightly more concentrated and jobs more dispersed.

The size of the restaurant sector is particularly sensitive to the weight households place on restaurant services.
When the relative appeal of locations changes little, even a large shift from dining out to cooking at home can leave the distribution of residents and jobs nearly unchanged.

\section*{Declaration on the Use of Artificial Intelligence (AI) Tools}

OpenAI's ChatGPT and Codex were used as supporting tools during the preparation and verification of this manuscript in 2026. 
Their assistance comprised four tasks. 
First, they assisted with literature verification, manuscript revision, grammar, readability, and the accuracy of written expression. 
Second, under the research design and instructions established by the author, they assisted in retrieving publicly available official data and checking data provenance, definitions, completeness, and consistency. 
Third, they helped compare the empirical results, tables, figures, and corresponding manuscript descriptions with the analysis outputs and code to identify possible discrepancies. 
Fourth, under the author's specific instructions, they assisted in adjusting figure layouts, font sizes, and visual presentation. 
The author reviewed and validated all analytical code, including code developed or revised with AI assistance, and verified the data processing, empirical results, figures, and manuscript text. 

All research questions, theoretical and empirical decisions, interpretations, and final revisions remained under the author's control. 
The author takes full responsibility for the accuracy, integrity, and reproducibility of the data processing, code, empirical results, figures, and submitted manuscript, including any errors that may arise. 

\clearpage
\bibliographystyle{plainnat}
\setlength{\bibsep}{2pt}
\bibliography{references}

\clearpage
\appendix
\setcounter{figure}{0}
\setcounter{table}{0}
\renewcommand{\thefigure}{A\arabic{figure}}
\renewcommand{\thetable}{A\arabic{table}}
\section{Household and local-equilibrium derivations}\label{app:proofs}

\subsection{Binding regimes, shadow costs, and substitution}

Fix the household's residence, workplace, and market conditions.
Under the assumptions in Section~\ref{sec:analysis}, strict concavity makes the household optimum unique.
Let $\phi(Q)$ be the maximum utility attainable at physical quantity $Q$ before imposing the food bounds.
Mixing two feasible allocations preserves the linear resource constraints, and concavity of utility makes $\phi$ concave on its feasible interval.
Let $Q^{\mathrm{free}}$ maximize $\phi$ on that interval.
If $Q^{\mathrm{free}} < Q_{\min}$, the best feasible quantity is $Q_{\min}$.
If $Q^{\mathrm{free}} > Q_{\max}$, it is $Q_{\max}$.
Otherwise $Q^{\mathrm{free}}$ remains optimal.
At equality a bound may have zero multiplier.

The household's Lagrangian weights the money and time slacks in Equation~\eqref{eq:household} by $\lambda_i$ and $\eta_i$.
For almost every variety, the purchase derivative in Equation~\eqref{eq:kkt} is the marginal utility per unit of variety measure.
By Equation~\eqref{eq:food}, an extra unit adds one unit to $Q_i$ and changes the service obtained from its channel.
The two quantity terms in the Lagrangian hence contribute $\mu_{L, i} - \mu_{U, i}$ to the marginal benefit.
At a regular optimum the envelope theorem differentiates those terms with respect to the bounds, yielding Equation~\eqref{eq:envelope}.

For the following calculations fix one household and omit its index.
At fixed utility and time costs, let $e$ denote the household's minimum money expenditure.
The envelope theorem gives $\partial e / \partial Q_{\min} = \mu_L / \lambda$ and $\partial e / \partial Q_{\max} = -\mu_U / \lambda$.
Let $p_a$ be the common price in group $a$ and $q_a^{\mathrm{comp}}$ the household's total compensated purchases from that group.
Holding the variety measure fixed, Shephard's lemma gives $\partial e / \partial p_a = q_a^{\mathrm{comp}}$.
Where the mixed partials are continuous, interchanging the order of differentiation gives
\begin{equation*}
    \frac{\partial q_a^{\mathrm{comp}}}{\partial Q_{\min}}
    = \frac{\partial (\mu_L / \lambda)}{\partial p_a}, \qquad
    \frac{\partial q_a^{\mathrm{comp}}}{\partial Q_{\max}}
    = -\frac{\partial (\mu_U / \lambda)}{\partial p_a}.
\end{equation*}

Let $\theta$ denote either $Q_{\min}$ or $Q_{\max}$, with the other bound fixed.
Differentiating a fixed binding identity $Q_{\mathrm{FRS}} + Q_{\mathrm{FSS}} = Q_{\min}$ or $Q_{\max}$ proves $dQ_{\mathrm{FRS}} = -dQ_{\mathrm{FSS}}$. 
When the binding bound changes, differentiation instead gives $dQ_{\mathrm{FRS}} + dQ_{\mathrm{FSS}} = d\theta$. 
Thus, fixed-bound derivatives with respect to income or food quotes have $dQ = 0$ but need not have $dQ_{\mathrm{FRS}} = dQ_{\mathrm{FSS}} = 0$. 

Consider a retailer in group $a$ with price $p$ and sales $y_a$.
Let $n$ be the mass of firms in a given restaurant group.
Hold the retailer's customer base and offer fixed at the initial optimum.
Keep factor prices and all other product prices unchanged.
The contribution of sales to the retailer's profit derivative is $(p - \partial C_a / \partial y_a) \, \partial y_a / \partial n$.
With a positive markup, this term is nonpositive if restaurant entry reduces that retailer's sales.
Other components of the full profit derivative remain unrestricted.

If a bound is strictly slack for every relevant household throughout a regular neighborhood, its multiplier is zero and small changes in its value leave all household optima feasible and optimal. 
Thus, the old equilibrium still solves all market conditions. 
Local uniqueness makes its allocation constant along this change. 

\subsection{Joint location choice and inclusive values}

Summing Equation~\eqref{eq:choice} over workplaces shows that the probability of living at $r$ is proportional to $\exp(I_h(r) / \sigma_h)$.
For the direct effects in Equation~\eqref{eq:envelope}, differentiation of the log sum gives
\begin{equation*}
    \frac{\partial I_h(r)}{\partial \theta}
    = \sum_j
        \frac{\exp(V_h(r, j) / \sigma_h)}
             {\sum_k \exp(V_h(r, k) / \sigma_h)}
        \frac{\partial V_h(r, j)}{\partial \theta}
    = \sum_j \alpha_h(j \mid r) \frac{\partial V_h(r, j)}{\partial \theta}.
\end{equation*}
For two residences $A$ and $B$, let $v_h = I_h(A) - I_h(B)$.
Under the same fixed market conditions as in Equation~\eqref{eq:envelope}, the difference in residential values satisfies
\begin{equation}\label{eq:shadowdiff}
    \begin{aligned}
        \frac{\partial v_h}{\partial Q_{\min}}
        & = -\sum_j \alpha_h(j \mid A) \mu_{L, (h, A, j)}
            + \sum_j \alpha_h(j \mid B) \mu_{L, (h, B, j)}, \\
        \frac{\partial v_h}{\partial Q_{\max}}
        & = \sum_j \alpha_h(j \mid A) \mu_{U, (h, A, j)}
            - \sum_j \alpha_h(j \mid B) \mu_{U, (h, B, j)}.
    \end{aligned}
\end{equation}

\subsection{The conditional market system and the local entry response}\label{app:local-system}

In equilibrium, prices, incomes, and food options adjust to a change in the bound.
Let $x$ collect the joint shares $\pi_h(r, j)$, omitting one pair per skill because the shares sum to one.
Let $n$ collect the masses $n_a$ of active groups of firms.
Both are column vectors, of lengths $d_x$ and $d_n$, respectively.
The bound $\theta$ is a scalar.

Let $y$ be the column vector of the $m$ remaining market unknowns.
These include factor prices, firm strategies, and nonlabor income.
Given the shares $x$, firm masses $n$, and bound $\theta$, write the $m$ independent market residuals as $\mathcal{F}(y, x, n, \theta)$.
For example, a labor market residual subtracts the supply $E_{hj}$ in Equation~\eqref{eq:population_employment} from the demand for skill $h$ at workplace $j$ in Equation~\eqref{eq:markets}.
Other rows impose land clearing where rents are positive, firm optimality, and the income identities.
The system $\mathcal{F} = 0$ sets each residual to zero.
In the matrix calculations below, subscripts on maps denote partial derivatives.
For example, the $(i, j)$ entry of the $m \times m$ matrix $\mathcal{F}_y$ is $\partial \mathcal{F}_i / \partial y_j$.

The first Jacobian in Proposition~\ref{prop:ge} is $\mathcal{F}_y$.
Since this matrix is nonsingular, the implicit function theorem gives a local solution $y(x, n, \theta)$.
Substituting it into Equation~\eqref{eq:choice} gives the vector $\mathcal{R}(x, n, \theta)$ of implied shares in the same coordinates as $x$.
The corresponding vector $\Pi(x, n, \theta)$ contains the optimized profits of the active groups.
Equations~\eqref{eq:choice} and \eqref{eq:entry} require
\begin{equation*}
    x = \mathcal{R}(x, n, \theta), \qquad \Pi(x, n, \theta) = 0.
\end{equation*}

For either map $Z$, a hat denotes its value before the substitution for $y$.
Differentiating $\mathcal{F} = 0$ and applying the chain rule to $\widehat{Z}$ yields
\begin{equation}\label{eq:reduction}
    \begin{aligned}
        y_v & = -\mathcal{F}_y^{-1} \mathcal{F}_v, \\
        Z_v & = \widehat{Z}_v - \widehat{Z}_y \mathcal{F}_y^{-1} \mathcal{F}_v,
        \qquad v \in \{ x, n, \theta \}, \quad Z \in \{ \mathcal{R}, \Pi \}.
    \end{aligned}
\end{equation}
Even at fixed $x$ and $n$, the derivatives in Equation~\eqref{eq:reduction} capture changes in factor prices and household income.
Firms can also adjust prices and quality.

Let $A = -\Pi_n$ and $B = \Pi_x$.
The $(a, b)$ element of $\Pi_n$ measures how entry in group $b$ changes profit per firm in group $a$.
The second Jacobian in Proposition~\ref{prop:ge} is $\Pi_n = -A$, so $A$ is invertible.
At fixed shares, differentiating the zero-profit conditions gives
\begin{equation*}
    \left. \frac{\partial n}{\partial \theta} \right|_x
    = A^{-1} \Pi_\theta.
\end{equation*}
Allowing the shares to vary adds the entry response $A^{-1} B \, dx$.
Its effect on household choices and the resulting coefficient matrix are
\begin{equation}\label{eq:feedback}
    K = \mathcal{R}_n A^{-1} B, \qquad S = I - \mathcal{R}_x - K,
\end{equation}
where $I$ is the $d_x \times d_x$ identity matrix.
The third Jacobian in Proposition~\ref{prop:ge} is $S$, the derivative of the difference between actual and implied shares after entry adjusts.
The full equilibrium derivatives are
\begin{equation}\label{eq:ge}
    \frac{dx}{d\theta}
    = S^{-1} \left( \mathcal{R}_\theta + \mathcal{R}_n A^{-1} \Pi_\theta \right),
    \qquad
    \frac{dn}{d\theta}
    = A^{-1} \left( B \frac{dx}{d\theta} + \Pi_\theta \right).
\end{equation}

\begin{proof}[Proof of Proposition~\ref{prop:ge}]
    Differentiating the choice and zero-profit equations gives
    \begin{equation*}
        (I - \mathcal{R}_x) \, dx - \mathcal{R}_n \, dn = \mathcal{R}_\theta \, d\theta,
        \qquad A \, dn = B \, dx + \Pi_\theta \, d\theta.
    \end{equation*}
    Eliminating $dn$ leaves $S$ as the coefficient on $dx$.
    Nonsingularity of $A$ and $S$ makes the joint system locally invertible and gives Equation~\eqref{eq:ge}.
    In particular, $dx / d\theta = 0$ exactly when
    \begin{equation*}
        \mathcal{R}_\theta + \mathcal{R}_n A^{-1} \Pi_\theta = 0.
    \end{equation*}
    The left side is the change in implied choice probabilities per unit change in the bound when the original shares are held fixed and entry adjusts.
    The omitted probability for each skill is one minus the sum of the retained probabilities.
    Hence this vector vanishes exactly when every probability has zero derivative in that calculation.
    All probabilities are positive, so this is equivalent to zero changes in all within-skill log odds.
    By Equation~\eqref{eq:choice}, each log odds ratio is a difference in $V_h$ divided by the fixed scale $\sigma_h$.
    All these differences have zero derivative precisely when every pair has the same utility derivative within each skill.
\end{proof}

If $S_0 = I - \mathcal{R}_x$ is also nonsingular, set $b = \mathcal{R}_\theta$ and $d = \mathcal{R}_n A^{-1} \Pi_\theta$.
The resolvent identity gives
\begin{equation}\label{eq:decomp}
    \frac{dx}{d\theta} = S_0^{-1} b + (S_0 - K)^{-1} d
        + (S_0 - K)^{-1} K S_0^{-1} b.
\end{equation}
The first term measures how location shares respond when entry is fixed.
The second measures how location shares respond when the bound changes profitability and induces entry or exit.
The third measures how entry feeds back into the first response.
This decomposition depends on the choice of variables retained in the system and applies locally.

To obtain Equation~\eqref{eq:decomp}, write the first part of Equation~\eqref{eq:ge} as $(S_0 - K)^{-1} (b + d)$ and apply the identity
\begin{equation*}
    (S_0 - K)^{-1} - S_0^{-1} = (S_0 - K)^{-1} K S_0^{-1}
\end{equation*}
to $b$.
Both inverses must exist.
The identity holds for any sign or size of the entries of $K$.
For an optimized firm facing market change $m$, the envelope response is $(p - C_y) D_m - \sum_h L_h^* w_{h, m} - T^* R_m + \Xi_m$, where $\Xi_m$ collects remaining demand, input-price, and rival-strategy effects.
Demand expansion and higher factor costs have opposing effects.
For the concentration index in Section~\ref{sec:numerical}, a local change in shares changes the index by $dI = 2 J \sum_k s_k \, ds_k$.
A gain of population in a relatively small cell may thus reduce concentration.

\subsection{Ownership and the aggregate resource identity}

Summing Equation~\eqref{eq:ownership} over residents gives $\sum_h M_h g_h = (1 - \delta)\mathcal{L} + \mathcal{K}$.
Sum the money budgets in Equation~\eqref{eq:household} across residents at their optimal expenditures, moving commuting expenditure to the spending side.
By Equation~\eqref{eq:entry}, food-sector revenues cover $\kappa \sum_a n_a y_a$ and food-sector wage and land payments exactly.
Competitive general production allocates output to its labor payments, land payments, and fixed-capital return.
Factor clearing in Equation~\eqref{eq:markets} cancels internal payments, including the housing land bill.
Households use the general good for consumption and travel.
Food firms use it as an input.
External landowners spend their rental income on exports, $X = \delta\mathcal{L}$.
Together these uses give Equation~\eqref{eq:resources}.
Actual firm sales equal household food purchases, giving its second line.
Household preparation time never enters this monetary cancellation.
The independent numerical resource check tests this identity rather than treating a redundant Walras equation as additional identification.

\section{Conditional tools outside the final-grid claims}\label{app:conditional}

This appendix derives conditions for instability, multiple equilibria, and threshold effects.
These results require additional assumptions about symmetry and market responses that remain untested on the final grids.

\subsection{Two sectors, multiple skills, and rank-one aggregation}

For two active sectors, indexed here by 1 for retail and 2 for restaurants, write $A = \bigl(\begin{smallmatrix} a_1 & -c_{12} \\ -c_{21} & a_2 \end{smallmatrix}\bigr)$ and $\Delta = a_1a_2 - c_{12}c_{21}$. Direct inversion gives
\begin{equation*}
    A^{-1} = \frac{1}{\Delta}
    \begin{pmatrix}
        a_2 & c_{12} \\
        c_{21} & a_1
    \end{pmatrix}.
\end{equation*}
If $a_1, a_2 > 0$, $c_{12}, c_{21} \ge 0$, and $\Delta > 0$, this inverse is elementwise nonnegative. Multiplying by a nonnegative profit shock then gives nonnegative entry responses in the specified coordinates. These are sufficient conditions, not implications of utility concavity, and this $2 \times 2$ test does not sign a many-location, many-technology inverse.

Now impose exchange symmetry on two locations.
Let $y_h$ denote skill $h$'s residential share in $A$, $\omega_h = M_h / N$, and $\mathbf{y}_0 = \tfrac{1}{2} \mathbf{1}$.
All additional workplace and joint-choice states must be uniquely and smoothly eliminable.
Let $z$ collect the antisymmetric food-market states satisfying $\Pi^D(z, \mathbf{y}, \theta) = 0$.
Assume $A_z = -\Pi_z^D$ is nonsingular and write $B_y = \Pi^D_{\mathbf{y}}$.
The reduced residential response is $\mathcal{P}_h = \Lambda(v_h / \sigma_h)$, where $\Lambda(t) = (1 + e^{-t})^{-1}$.
Since $z_{\mathbf{y}} = A_z^{-1}B_y$ and $\Lambda'(0) = 1 / 4$, its symmetric-point Jacobian is
\begin{equation}\label{eq:threshold}
    \mathsf{M}_{hk} = \frac{1}{4 \sigma_h}
        \left[ v_{h, y_k} + v_{h, z} A_z^{-1} (B_y)_{\cdot k} \right].
\end{equation}
For the specified continuous-time adjustment $\dot{\mathbf{y}} = \mathcal{P}(\mathbf{y}, \theta) - \mathbf{y}$, the Jacobian is $\mathsf{M} - I$.
Hence $\max\operatorname{Re}\operatorname{spec}(\mathsf{M}) < 1$ implies local asymptotic stability, and a value above one implies instability.
Equality is inconclusive.
For a right eigenvector $e_R$ of $\mathsf{M}$ with $\boldsymbol{\omega}^\top e_R = 0$, the residential shares of individual skill groups can change while the aggregate residential share stays fixed to first order.

The scalar restriction requires that both $v_h$ and $\Pi^D$ depend on $\mathbf{y}$ only through $x = \boldsymbol{\omega}^\top \mathbf{y}$.
It is stronger than identical preferences.
Write $A = -\Pi_z^D$, $b = \Pi_x^D$, and $z_x = A^{-1}b$.
For $H(x, \theta) = \sum_h \omega_h \Lambda(v_h / \sigma_h) - x$,
\begin{equation}\label{eq:rankone}
    \Psi = \sum_h \frac{\omega_h}{4 \sigma_h} (v_{h, x} + v_{h, z} A^{-1} b), \qquad
    H_x(1 / 2, \theta) = \Psi - 1.
\end{equation}
The Jacobian is $u\boldsymbol{\omega}^\top$, with $u_h = (v_{h, x} + v_{h, z}A^{-1}b) / (4\sigma_h)$, so its sole possibly nonzero eigenvalue is $\Psi$. This proves the scalar threshold under the restriction. If $H$ is continuous on $[\epsilon, 1 - \epsilon]$, its choice map points strictly inward at both endpoints, and $\Psi > 1$, then $H$ is negative immediately left of $1 / 2$ and positive immediately right. The intermediate-value theorem gives at least one further root in each half interval. Without the global inward and continuity premises this argument supplies no extra equilibria.

\subsection{Threshold derivatives and local bifurcation limits}

Along a smooth symmetric branch with fixed $\sigma_h$, set $q = A^{-1}b$. Differentiating $Aq = b$ gives $q_\theta = A^{-1}(b_\theta - A_\theta q)$. Thus
\begin{equation}\label{eq:thresholdderivative}
    \Psi_\theta = \sum_h \frac{\omega_h}{4 \sigma_h}
        \left[ v_{h, x\theta} + v_{h, z\theta} q
        + v_{h, z} A^{-1} (b_\theta - A_\theta q) \right].
\end{equation}
These derivatives include market adjustments.
Symmetric wages and rents may change even though $z(1 / 2, \theta) = 0$.
For the unrestricted multi-skill formula, apply the same product rule to each column of Equation~\eqref{eq:threshold}.
Suppose the leading eigenvalue $\lambda_*$ is real, simple, and isolated.
Let $e_L$ and $e_R$ be its left and right eigenvectors with $e_L^\top e_R \ne 0$.
Differentiating $\mathsf{M} e_R = \lambda_*e_R$ gives $\lambda_{*, \theta} = e_L^\top \mathsf{M}_\theta e_R / (e_L^\top e_R)$.
This standard perturbation formula does not establish symmetry breaking for a complex leading pair.

In the scalar case only, positive $v_{h, z}$, $b$, and $A$ imply $f_h = v_{h, z}b / A > 0$ and $d\log f_h / d\theta = v_{h, z\theta} / v_{h, z} + b_\theta / b - A_\theta / A$. Nonnegative $v_{h, x\theta}$ and a nonnegative weighted sum of the $f_h$ responses, with at least one strict positive contribution in total, are sufficient for $\Psi_\theta > 0$. The reversed weighted conditions imply weakening. These economic restrictions are not established by the quantity bounds alone.

For the local bifurcation argument, assume exchange symmetry and sufficient joint smoothness.
Define $G(\theta) = \Psi(\theta) - 1$.
At the threshold $\theta^*$, require $G(\theta^*) = 0$ and $G_\theta(\theta^*) \ne 0$.
The cubic coefficient must satisfy $b_3(\theta^*) = H_{xxx}(1 / 2, \theta^*) / 6 \ne 0$.
The odd Taylor expansion is $H(1 / 2 + y, \theta) = G(\theta)y + b_3(\theta^*)y^3 + o(| y |^3 + | G | | y |)$.
Dividing by a nonzero $y$ gives the conditional leading-order relation
\begin{equation*}
    x_\pm - \tfrac{1}{2} = \pm \sqrt{-G(\theta) / b_3(\theta^*)} + o(\sqrt{| G |})
\end{equation*}
on its admissible side.
With $b_3 < 0$ and $G > 0$, the nonzero roots have $H_x \simeq -2 G < 0$ under the specified scalar dynamic.
A threshold crossing alone supplies neither the nonzero cubic coefficient nor the required branch regularity.
Along this selected supercritical branch, the residential sum of squared shares $C_N = x^2 + (1 - x)^2$ satisfies $C_N - 1 / 2 = -2 G / b_3(\theta^*) + o(G)$.
With a uniformly differentiable remainder, $dC_N / d\theta = -2 \Psi_\theta(\theta^*) / b_3(\theta^*) + o(1)$.
On the symmetric branch $x = 1 / 2$ itself, $dx / d\theta = 0$.
None of these scalar asymptotics is a result for the final grid.

\subsection{What a global existence argument would require}

For a correctly specified conditional-market variational inequality on a nonempty compact convex set $\mathcal{U}$, continuity of $\mathcal{F}$ and a uniformly positive-definite symmetric Jacobian part imply a unique conditional solution.
For any $\gamma > 0$, a fixed point of the continuous map $u \mapsto \operatorname{Proj}_{\mathcal{U}}(u - \gamma \mathcal{F}(u))$ exists by Brouwer and satisfies the variational inequality. If two solutions existed, their inequalities would contradict strong monotonicity. Comparing inequalities at two parameter values gives $\| u^*(\xi) - u^*(\xi') \| \le (L_\xi / m) \| \xi - \xi' \|$ when parameter dependence has Lipschitz bound $L_\xi$ and monotonicity constant $m > 0$.

To apply the same argument to entry and location choices jointly, take a nonempty compact convex domain.
Every point in this domain must be feasible given the available resources.
Both location choice and projected entry must map the domain into itself.
Potential profit must be continuous at zero entry and strictly negative at the artificial upper entry boundary. 
A Brouwer fixed point then exists. 
A projected-entry fixed point cannot lie at that upper boundary because profit is negative there.
At zero entry the fixed point implies nonpositive profit, and at an interior positive measure it implies zero profit.
Thus it satisfies Equation~\eqref{eq:entry}. 
Positive fixed labor and land requirements can violate feasibility away from equilibrium. 
This fixed point argument therefore requires a domain on which factor supplies can accommodate all proposed entry levels.

\section{Numerical specification, certification and supporting results}\label{app:numerical}

\subsection{Functions, units and complete structural coefficients}\label{app:functions}

The utility and competitive production functions appear in Equations~\eqref{eq:numeric_utility} and \eqref{eq:numeric_production}. The CRRA reference satisfies $b_\rho'(1) = 1$, and quantities have no mapping to calories or currency. Here the remaining units, access technology, and enterprise coefficients complete the numerical specification.

Grid cells tile $[-0.5, 2.5]^2$. Their centers are $-0.5 + (v - \tfrac{1}{2})3 / n$, $v = 1, \ldots, n$, on each axis for $n = 3$ or 11. Physical cell area is $9 / J$ and is the density denominator in all maps. Monetary commuting costs are $0.025d_{rj}$ and commuting time is $0.05d_{rj}$. The numerical nonwork time endowment is $\bar{\ell} = 1$. The effective distance for a food purchase is
\begin{equation}
    D_s(r, j, k) = \chi_s d_{rk} + (1 - \chi_s) d_{jk}, \qquad
    \chi_{\mathrm{FRS}} = 0.75, \quad \chi_{\mathrm{FSS}} = 0.25.
    \label{eq:numeric_access}
\end{equation}
Monetary access cost per physical unit is $0.045D_{\mathrm{FRS}}(r, j, k)$ in retail and $0.060D_{\mathrm{FSS}}(r, j, k)$ in food service. Total household time per unit is $0.045D_{\mathrm{FRS}}(r, j, k) + 0.05$ for retail and $0.055D_{\mathrm{FSS}}(r, j, k)$ for food service. The extension allows two restaurant technologies, labeled 1 and 2. Each variety uses one technology. Both share the same access costs and enter the same restaurant service aggregate. They differ only in input requirements. The distance weights favor proximity to home for FRS and to work for FSS while permitting purchases everywhere. The constant 0.05 is household preparation, using no enterprise labor or numeraire goods.

For skill-labor or land input $b$, each operating enterprise requires $f_b + u_b y + v_b z^2 y + d_b y^2$.
Tables~\ref{tab:paper-v1-tech} and~\ref{tab:paper-hv2-tech} give every coefficient.
Cost is $0.26y$ plus factor payments.
Aggregate input multiplies the full expression by enterprise measure.
Inactive groups use zero actual factors, but potential entrants pay operating fixed costs.

\begin{table}[!htbp]
\centering\small
\caption{Input requirements in V1 (both grid resolutions).}
\label{tab:paper-v1-tech}
\begin{tabular}{llrrrr}
\toprule
Technology & Input & Fixed $f$ & Processing $u$ & Quality $v$ & Throughput $d$ \\
\midrule
FRS & Low-skill labor & 0.03 & 0.1 & 0.018 & 0.1867806 \\
FRS & High-skill labor & 0.01125 & 0.02 & 0.012 & 0.037356119 \\
FRS & Land & 0.01875 & 0.018 & 0.006 & 0.033620507 \\
FSS & Low-skill labor & 0.027 & 0.12 & 0.01 & 0.30681434 \\
FSS & High-skill labor & 0.01575 & 0.05 & 0.03 & 0.12783931 \\
FSS & Land & 0.01575 & 0.026 & 0.01 & 0.06647644 \\
\bottomrule
\end{tabular}
\par\smallskip
\begin{minipage}{\linewidth}\footnotesize
\textit{Notes.} Per-enterprise input is $f + uy + vz^2y + dy^2$, with physical sales $y$ and quality $z$.
Labor is measured by skill and land by area.
Each coefficient converts its term into the input units shown in that row.
All are illustrative model coefficients.
Actual aggregate inputs multiply this expression by enterprise measure.
Coefficients are rounded.
\end{minipage}
\end{table}
\begin{table}[!htbp]
\centering\small
\caption{Food-service input requirements in HV2 (both grid resolutions).}
\label{tab:paper-hv2-tech}
\begin{tabular}{llrrrr}
\toprule
Technology & Input & Fixed $f$ & Processing $u$ & Quality $v$ & Throughput $d$ \\
\midrule
1 & Low-skill labor & 0.0297 & 0.132 & 0.009 & 0.33749577 \\
1 & High-skill labor & 0.014175 & 0.045 & 0.033 & 0.11505538 \\
1 & Land & 0.014175 & 0.0234 & 0.011 & 0.059828796 \\
2 & Low-skill labor & 0.0243 & 0.1026 & 0.011 & 0.26232626 \\
2 & High-skill labor & 0.017325 & 0.05225 & 0.027 & 0.13359208 \\
2 & Land & 0.017325 & 0.02717 & 0.009 & 0.06946788 \\
\bottomrule
\end{tabular}
\par\smallskip
\begin{minipage}{\linewidth}\footnotesize
\textit{Notes.} Per-enterprise input is $f + uy + vz^2y + dy^2$, with physical sales $y$ and quality $z$.
Labor is measured by skill and land by area.
Each coefficient converts its term into the input units shown in that row.
All are illustrative model coefficients.
Actual aggregate inputs multiply this expression by enterprise measure.
Coefficients are rounded.
\end{minipage}
\end{table}

External land ownership is $\delta = 0.5$ in each cell.
Resident shares $(0.6, 0.4)$ imply equal retained rent per person.
Residents share capital returns equally.
At each trial solution, the solver multiplies each group's profit per firm by its operating mass.
It distributes the sum equally across residents.
At equilibrium this term vanishes by Equation~\eqref{eq:entry}.
Exports equal half of total land rent.
Food production uses $0.26 \sum_a n_a y_a$ units of the general good.
The balance covers household consumption, travel expenses, and exports.
Factor payments already remunerate the enterprise inputs and are not additional goods uses.

The parameter file records each value at double precision along with its unit and source.
It also provides hashes for verification.
Its historical starting vectors and numerical budgets document computations.
Initial-bound fractions do not represent actual binding shares.

\subsection{Equilibrium algorithm and economic certification}\label{app:algorithm}

For proposed markets and entry, household dual solutions select admissible KKT branches among free, lower-bound and upper-bound food choices.
Closed conditional expressions determine general consumption, housing and leisure.
The remaining system enforces money, time and food consistency.
An analytic dual Hessian supplies responses, checked through independent R and compiled interfaces.
The household target is $10^{-11}$, with 60 Newton iterations and 30 line-search trials in the final stable interface.

An individual atomistic variety takes household multipliers as given when optimizing price and quality.
A market-wide perturbation instead requires household reoptimization.
Firms value both fixed and variable inputs at the prevailing positive factor prices.
The enterprise optimizer uses the demand structure to bound the admissible combinations of price and quality, including the remaining tail, and subdivides price intervals until it has upper and lower profit bounds.
The retained computation allows at most 8192 boxes and requires certificate width divided by fixed cost no greater than $10^{-9}$.
The bounds use double precision with a rounding allowance, rather than formal interval arithmetic.
Failure to close a tail or box budget produces an unresolved certificate rather than an accepted optimum.
Active strategies must attain their global bounds to the stated tolerance.
Zero-entry groups must have nonpositive potential profit to the economic tolerance.

The outer system jointly updates markets, entry and location allocations. 
Its normalized root target is $2 \times 10^{-10}$, with a trust radius of 0.8 and up to 18 line-search trials. 
Historical direct and limited retry budgets are 48 and 72 iterations.
The archive records which attempts actually occurred.
Food-entry complementarity admits zero enterprise measures. 
The raw small system residual remains distinct from the economic acceptance test. 
A candidate root can fail because a household is infeasible or because an entrant has a feasible profitable deviation. 
Refined conditional price checks and stable household residual evaluations preserve the same economic equations and thresholds.

Every certified state passes the $10^{-7}$ normalized economic standard.
For each household, the checks reconstruct physical food consumption from purchases across locations and verify both budgets.
The checks verify nonnegativity and the KKT conditions, including the signs of the multipliers.
An independent calculation identifies households at the minimum or the cap.

For each firm, sales must match demand at the optimal price and quality.
The checks also verify labor and land use.
The free-entry test requires zero profit for active firms and nonpositive potential profit for inactive groups.

Labor markets must clear for each skill at each workplace.
Land use in each cell must respect the endowment, with zero rent on slack land.
The resource checks reconcile food sales with purchases and verify the general-good balance, including exports.
A separate check verifies the allocation of ownership income.
Spatial tests check each skill's fixed population and the normalization of its joint choice probabilities.
Fixed preparation time enters household time exactly once and never enters enterprise factor use.
The largest retained V1 four-state economic check is $1.9307 \times 10^{-8}$.
The corresponding maxima for HV2 $3 \times 3$ and its certified $11 \times 11$ states are $1.4789 \times 10^{-8}$ and $6.3589 \times 10^{-9}$.

Finite asymmetric restarts return to the certified V1 large-grid branches, including M3 in its later repair archive. The HV2 small-grid M3 restart initially failed to descend before its authorized follow-up returned to the certified branch. Large-grid HV2 M2 also has a certified asymmetric restart. Earlier root and interface failures remain archived. These tests describe finite initializations and do not establish global uniqueness or dynamic stability.

\subsection{Local policy general-equilibrium validation}\label{app:local-validation}

The four derivative branches use the final V1 and HV2 $3 \times 3$ economies at M1 and M2.
The calculations first differentiate the complete fixed-set system, then eliminate conditional markets using $\mathcal{F}_y$.
The resulting matrices form $A = -\Pi_n$, the entry feedback $K$ and the spatial Schur matrix $S$.
Independent conditional central differences at three steps check the assembled blocks.
The comparison with the full implicit system checks the elimination itself.
The maximum reported difference is $2.3448 \times 10^{-13}$.
The three terms of the resolvent decomposition add to the full derivative within $2.1684 \times 10^{-17}$.

Independent equilibria at $\theta - h$ and $\theta + h$, for $h = 10^{-4}$ and $5 \times 10^{-5}$, provide the policy test. For M1, $\theta$ is the lower bound. 
For M2, it is the upper bound, so a positive change relaxes the cap. 
All 16 effective endpoints preserve the same active and binding sets, pass complete economic and enterprise certification, and satisfy the local regularity checks. 
A data interface error required recomputing eight V1 endpoints.
All HV2 endpoints passed on the first attempt.

\begin{table}[!htbp]
\centering\small
\caption{Local policy validation and matrix conditioning on $3 \times 3$ branches.}
\label{tab:paper-derivatives}
\begin{tabular}{lrrrrrr}
\toprule
 & \multicolumn{3}{c}{Condition number} & \multicolumn{3}{c}{Maximum absolute derivative error} \\
\cmidrule(lr){2-4}\cmidrule(lr){5-7}
Branch & $\mathcal{F}_y$ & $A$ & $S$ & Probability & Entry & $I$ \\
\midrule
V1 M1 & 41.01 & 35.95 & 24.81 & $3.64\! \times \! 10^{-10}$ & $1.26\! \times \! 10^{-7}$ & $3.00\! \times \! 10^{-9}$ \\
V1 M2 & 39.17 & 36.98 & 25.72 & $3.88\! \times \! 10^{-10}$ & $9.85\! \times \! 10^{-8}$ & $8.80\! \times \! 10^{-10}$ \\
HV2 M1 & 42.20 & 46.63 & 25.23 & $1.26\! \times \! 10^{-9}$ & $1.08\! \times \! 10^{-6}$ & $8.83\! \times \! 10^{-9}$ \\
HV2 M2 & 40.53 & 56.99 & 26.43 & $3.58\! \times \! 10^{-10}$ & $1.27\! \times \! 10^{-7}$ & $1.27\! \times \! 10^{-9}$ \\
\bottomrule
\end{tabular}
\par\smallskip
\begin{minipage}{\linewidth}\footnotesize
\textit{Notes.} Maximum over policy steps $10^{-4}$ and $5 \times 10^{-5}$, comparing the implicit derivative with central differences of independently certified endpoints.
M1 increases the minimum and M2 relaxes the cap.
All endpoint pairs preserve the active and binding sets.
Errors are levels per physical-food bound unit.
$I$ is the residential or employment concentration index $J \times \mathrm{HHI}$.
Its column gives the larger error.
\end{minipage}
\end{table}

Table~\ref{tab:paper-derivatives} reports the worst error across the two policy steps, by branch, and the condition numbers of the three required matrices.
The spatial Schur matrix has condition numbers between 24.81 and 26.43.
The largest listed condition number is 56.99 for the HV2 M2 entry block.
Maximum errors across all branches are $1.2600 \times 10^{-9}$ for joint probabilities, $1.0756 \times 10^{-6}$ for entry and $8.8300 \times 10^{-9}$ for the concentration derivative.
The corresponding absolute tolerances are $10^{-6}$, $10^{-5}$, and $10^{-6}$.
The limits for scaled block errors and matrix condition numbers are $10^{-6}$ and $10^8$, respectively.
The numerical checks apply to the four local comparisons in the table.

\begin{figure}[!htbp]
\centering
\includegraphics[width=\linewidth]{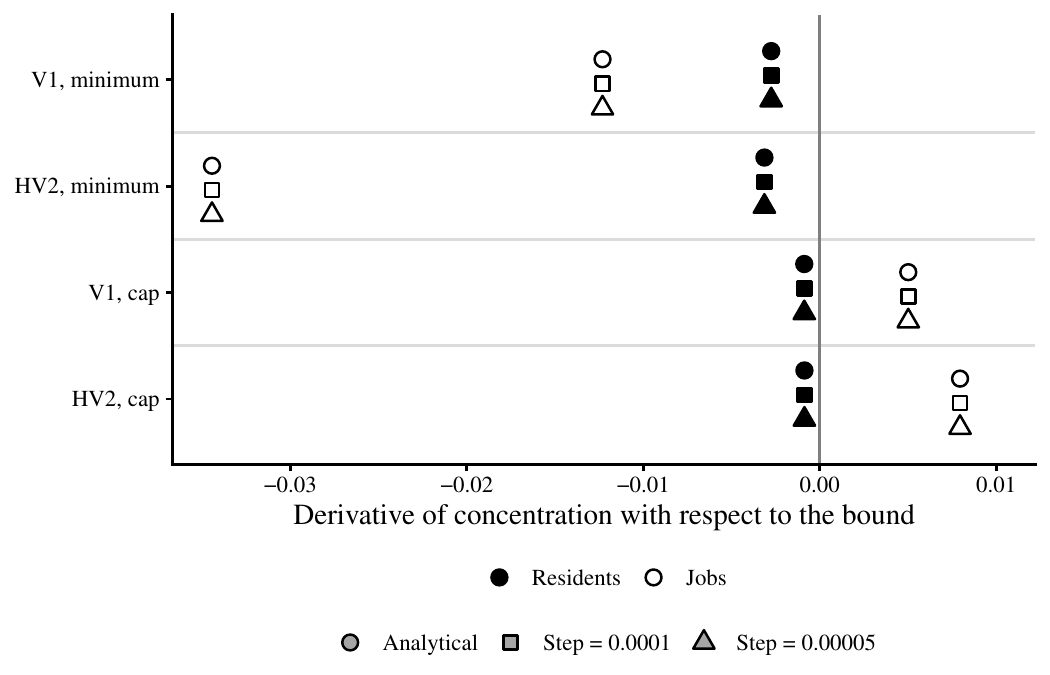}
\caption{Local responses of residential and employment concentration on the $3 \times 3$ grid.
The horizontal axis gives the derivative of $I$ with respect to the minimum in M1 and the cap in M2.
A positive change in the bound tightens the minimum or relaxes the cap.
Circles show the derivatives implied by Equation~\eqref{eq:ge}.
Squares and triangles show central differences at two step sizes.}
\label{fig:paper-local-ge}
\end{figure}

Figure~\ref{fig:paper-local-ge} shows that the analytical and numerical derivatives agree at both step sizes.
Increasing the minimum lowers both indices locally.
Relaxing the cap lowers residential concentration slightly and raises employment concentration.
The additional conditions for the threshold and bifurcation results in Appendix~\ref{app:conditional} remain unverified on the final grid.

\subsection{Heterogeneous food service, sensitivity and scale}\label{app:heterogeneity}

HV2 adds technologies 1 and 2 within FSS. Their labels identify input structures, without assigning consumer income or equilibrium quality. Table~\ref{tab:paper-hv2-tech} already incorporates the approved 0.95 adjustment to technology~2 processing and throughput.

\begin{figure}[!htbp]
\centering
\includegraphics[width=\linewidth]{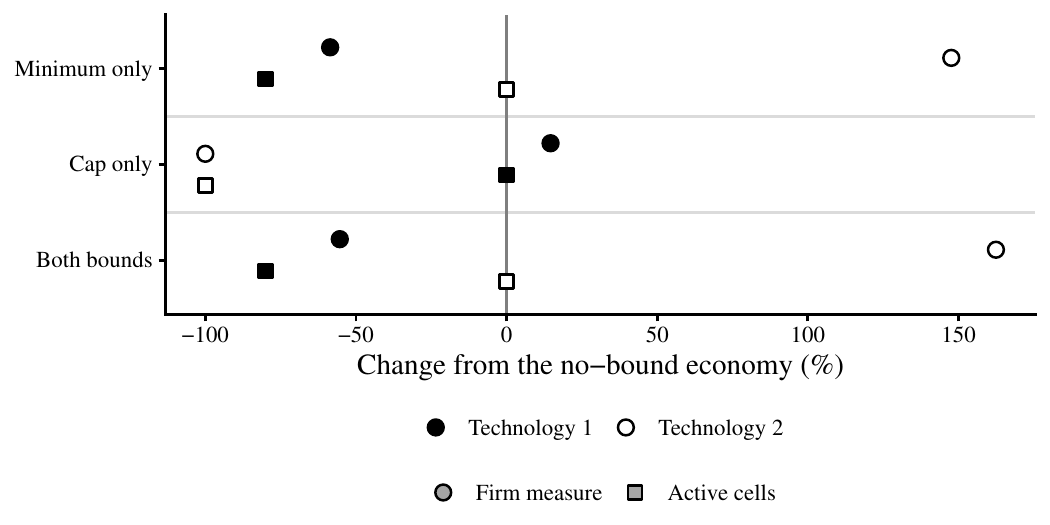}
\caption{Changes in restaurant activity by technology on the $3 \times 3$ grid (HV2).
Each percentage change uses the same technology's no-bound value.
In M0, technology~1 operates in five cells and technology~2 in four.
A fall of $100\%$ indicates exit from the city.}
\label{fig:paper-hv2}
\end{figure}

Table~\ref{tab:paper-hv2} gives equilibrium levels on the $3 \times 3$ grid, and Figure~\ref{fig:paper-hv2} shows how each technology responds to the bounds.
In M0, both technologies operate at four common locations.
Their total measures are 2.869 and 0.254.
In M1 and M3, technology~1 contracts from five cells to one.
The measure of firms using technology~2 rises even though the number of cells they occupy remains at four.
The two technologies no longer share a cell.
In M2, technology~2 exits.
Its sales and factor use fall to zero, and its average quality is undefined.
The lower bound binds for 60\% in M1 and M3, and the upper bound binds for 28.883\% in M2 and 38.706\% in M3.

\begin{table}[!htbp]
\centering\small
\caption{Certified HV2 $3 \times 3$ food-service and spatial outcomes.}
\label{tab:paper-hv2}
\begin{tabular}{lrrrrr}
\toprule
State & $n_{1}$ & $n_{2}$ & Common cells & Residential $I$ & Employment $I$ \\
\midrule
M0 & 2.8692 & 0.2542 & 4 & 1.000442 & 1.016127 \\
M1 & 1.1888 & 0.6293 & 0 & 1.000329 & 1.013438 \\
M2 & 3.2879 & 0.0000 & 0 & 1.000455 & 1.015812 \\
M3 & 1.2808 & 0.6670 & 0 & 1.000365 & 1.013197 \\
\bottomrule
\end{tabular}
\par\smallskip
\begin{minipage}{\linewidth}\footnotesize
\textit{Notes.} $n_{1}$ and $n_{2}$ are citywide continuous enterprise measures.
Common cells contain positive measures of both technologies.
Both technologies can operate in the city without sharing a cell.
$I = 9 \sum_k s_k^2$ with the relevant marginal shares.
All states are certified finite numerical examples.
The large-grid M1 and M3 candidates are uncertified and supply no equilibrium values.
\end{minipage}
\end{table}

The same physical city on $11 \times 11$ cells has certified HV2 M0 and M2 states.
Their measures of technology~2 are 0.3426 and 0.2353.
Both technologies operate at four common cells in M0 and 12 in M2.
The M2 upper-binding share is 20.227\%.
In contrast to small-grid M2, technology~2 survives.
Large-grid M1 and M3 candidates admit feasible positive-profit retail deviations at the four corners and fail global enterprise certification.
The comparison on this grid therefore covers only M0 and M2.

\begin{table}[htbp]\centering\small
\caption{Parameter sensitivity in the nine-cell benchmark}\label{tab:sensitivity}
\begin{tabular}{lrrr}\toprule
Food input per unit ($\kappa$) & 0.2574 & 0.2600 & 0.2626\\
Change from reference & $-1\%$ & 0 & $+1\%$\\\midrule
No-bound restaurant measure & 1.9724 & 1.9704 & 1.9683\\
Restaurant measure (minimum only) (\% change) & $-47.6$ & $-49.1$ & $-50.5$\\
Restaurant measure (cap only) (\% change) & 7.2 & 6.6 & 5.9\\
Restaurant measure (both bounds) (\% change) & $-38.8$ & $-40.8$ & $-42.9$\\
Residential index change (cap only) ($\times 10^4$) & 0.36 & 0.33 & 0.31\\
Employment index change (cap only) ($\times 10^4$) & $-3.50$ & $-3.38$ & $-3.26$\\\midrule
Restaurant preference weight ($\beta_{\mathrm{FSS}}$) & 0.172 & 0.176 & 0.180\\
No-bound restaurant measure & 0.0000 & 1.9704 & 4.4138\\
No-bound food spending / gross income (\%) & 33.80 & 35.16 & 37.11\\\bottomrule
\end{tabular}
\par\smallskip
\begin{minipage}{\linewidth}\footnotesize
\textit{Notes.} Only the named parameter changes in each block.
Upper-block regime effects use the no-bound equilibrium in the same column.
All eight alternative input-cost equilibria satisfy the original market and enterprise tests.
The lower block reports previously certified preference perturbations.
The two grids need not have the same response magnitudes.
\end{minipage}
\end{table}

The food-input experiment varies a cost faced by both channels. The preference experiment changes the attraction of one channel relative to the other, bringing restaurants across the entry margin. At the higher preference weight, all four regimes support restaurants, but some residential concentration and quality effects differ in sign from the reference specification. Neither exercise verifies a continuous range of parameters on the large grid.

Both grids describe the same city with the same endowments and travel costs.
To compare densities and regional shares, each fine cell is allocated to the nine coarse regions in proportion to the area of overlap.
Selected directions persist, while interactions and technology survival can change.
Two grids and finite branch tests establish neither resolution convergence nor a discretization error bound.

A separate historical CRRA experiment with all land internally owned and unequal skill land shares failed the enterprise test for its small-grid M3, with a feasible retail profit deviation about $8.43 \times 10^{-6}$ of fixed cost.
That experiment and the present HV2 large-grid failures concern different economies.
The tables exclude both sets of failed cases.

\clearpage
\subsection{Residential and employment density}\label{app:levels}

\begin{figure}[!htbp]
\centering
\includegraphics[width=\linewidth]{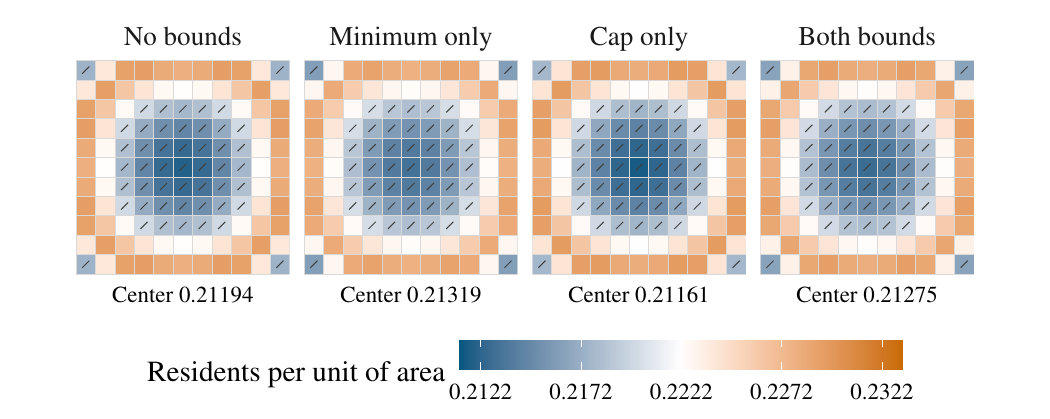}
\caption{Residential density in the benchmark city (V1) on the $11 \times 11$ grid.
Each cell contains $N_r$ residents and has area $9 / 121$.
Blue cells with diagonal marks fall below the city average of $2 / 9$ residents per unit of area.
Orange cells lie above it.
Each number gives the density in the central cell.}
\label{fig:paper-residential-level}
\end{figure}

\begin{figure}[!htbp]
\centering
\includegraphics[width=\linewidth]{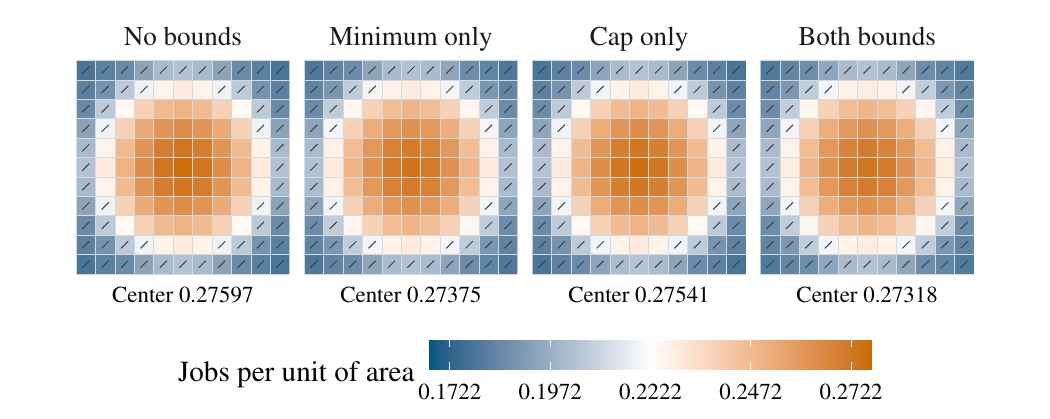}
\caption{Employment density on the same grid.
Each cell contains $\sum_h E_{hj}$ jobs.
The area of each cell is $9 / 121$, and the city average is $2 / 9$ jobs per unit of area.
The colors and marks follow Figure~\ref{fig:paper-residential-level}, with a wider scale because employment varies more across cells.
The numbers give density in the central cell.}
\label{fig:paper-employment-level}
\end{figure}

Figures~\ref{fig:paper-residential-level} and~\ref{fig:paper-employment-level} give the density levels underlying the changes from M0 in Figure~\ref{fig:paper-density-change}.
Under all four regimes, the central cell has the lowest residential density and the highest employment density.
With the minimum alone, residential density there rises from 0.21194 to 0.21319 while job density falls from 0.27597 to 0.27375.
Both move closer to the city average.

\end{document}